\documentclass[11pt,a4paper]{article}
\usepackage[T1]{fontenc}
\usepackage{lmodern}
\usepackage[margin=24mm,headheight=15pt]{geometry}
\usepackage{amsmath,amssymb,amsthm,mathrsfs,mathtools,bm}
\usepackage{graphicx,booktabs,array,tabularx}
\usepackage[numbers,sort&compress]{natbib}
\usepackage{microtype}
\usepackage{caption}
\usepackage{placeins}
\usepackage{fancyhdr}
\usepackage{graphicx}
\usepackage{subcaption}
\usepackage{float}
\usepackage{booktabs}

\usepackage[dvipsnames]{xcolor}
\usepackage[colorlinks=true,linkcolor=MidnightBlue,citecolor=MidnightBlue,urlcolor=MidnightBlue]{hyperref}
\graphicspath{{collision_figures/}}
\allowdisplaybreaks[2]
\numberwithin{equation}{section}
\newtheorem{proposition}{Proposition}[section]
\newcommand{\ii}{\mathrm{i}}

\DeclareMathOperator{\sech}{sech}

\title{The soliton synchronization in the Ablowitz--Ladik lattice:
	Controlled generation and local characterization of large-amplitude waves}

\author{
	An-Yao Jin, Rui Guo%
	\thanks{Corresponding author. Email: \texttt{gr81@sina.com}}
	\\[0.8em]
	\textit{School of Mathematics, Taiyuan University of Technology,}
	\\
	\textit{Taiyuan 030024, China}
}

\date{}

\begin{document}
 \maketitle

\vspace{-2.0em}
\begin{abstract}
In discrete lattices, the synchronous collision of solitons can generate transient peaks whose instantaneous amplitude exceeds the sum of the amplitudes of individual incident solitons. 
We investigate large-amplitude waves generated by soliton synchronization and their local resemblance to discrete rogue waves in the focusing Ablowitz--Ladik equation.
 By synchronizing the asymptotic middle states of the solitons, the soliton synchronization can be achieved. For fixed incident soliton amplitudes, the peak amplitude increases monotonically with the lattice spacing and depends on the location of the collision center relative to the lattice sites. When the collision regions are well separated, the collision sites, the spectator soliton, and the phase compatibility condition jointly constrain the attainment of the respective maximal amplitudes. Furthermore, we fit first- and second-order discrete Peregrine soliton solutions to local wave profile near the synchronized collision points and compare the ability of the two fitting schemes to capture the local amplitude and phase profiles. These results provide theoretical guidance for controlling the formation of large-amplitude waves with single or multiple peaks in discrete lattices.

	\vspace{7mm}\noindent\emph{Keywords}: Ablowitz--Ladik equation; soliton synchronization; large-amplitude waves; discrete Peregrine soliton solutions
\end{abstract}

\newpage
\section{Introduction}
\hspace{0.7cm}In periodically arranged discrete optical waveguide arrays, linear coupling between adjacent waveguides induces discrete diffraction of the optical field \cite{ref1,ref2}. The self-localization effect arising from focusing nonlinearity can compete with discrete diffraction and reach an equilibrium, thereby supporting the formation of discrete optical solitons \cite{ref3,ref4}. For Kerr nonlinear waveguide arrays where only nearest-neighbor coupling is considered, the coupled-mode theory (or tight-binding approximation) can be employed to describe their propagation dynamics as the discrete nonlinear Schrödinger equation (DNLS), which has become a pivotal mathematical model for investigating the propagation and localization behaviors of discrete optical solitons \cite{ref5}. However, the standard DNLS equation adopts an local on-site cubic nonlinear term, and its lattice discreteness breaks continuous translational invariance, resulting in different energies between on-site and inter-site localized states, which in turn generates the Peierls--Nabarro (PN) potential barrier \cite{ref6,ref7,ref8}. Distinct from the standard DNLS equation, Ablowitz and Ladik proposed a discrete nonlinear Schrödinger equation with a completely integrable structure, known as the Ablowitz--Ladik (AL) equation \cite{ref9,ref10}.
\begin{equation}
	\ii U_{n,t}+\frac{U_{n+1}+U_{n-1}-2U_n}{h^2}
	+|U_n|^2(U_{n+1}+U_{n-1})=0,
	\qquad n\in\mathbb Z,\quad h>0.
	\label{s01}
\end{equation}
Here, $n$ denotes the lattice site index, $n\in\mathbb Z$, $h$ is the lattice spacing between adjacent sites, and $t$ is a continuous time variable. $U_n = U(x,t)$ represents the complex-valued field amplitude, with $x=nh$ being the physical coordinate of the lattice site. $U_{n,t}$ denotes the derivate with respect to variable $t$.
The nonlocal nonlinearity and the absence of the PN barrier distinguish the AL equation from the standard DNLS equation \cite{ref6,ref11}, while its complete integrability allows for the explicit construction of a rich family of nonlinear wave solutions \cite{ref12,ref13,ref14}. 

These solutions range from spatially localized bright solitons on a zero background to spatiotemporally localized discrete Peregrine solitons on a nonzero background \cite{ref15,ref16,ref17,ref18}. Ankiewicz et al. \cite{ref19} constructed first-order and special second-order Peregrine soliton solutions of the AL equation using the Hirota bilinear method, and found that their peak amplitudes can exceed those of the corresponding Peregrine solitons solutions of the continuous nonlinear Schrödinger (NLS) equation. Subsequently, Ohta et al. \cite{ref20} derived arbitrary-order rogue wave solutions via the bilinear method, and revealed the dependence of their peak amplitudes on the positions of the wave centers relative to the lattice sites. For non-traveling fundamental rogue waves with the same background amplitude, the peak amplitude of on-site rogue waves is higher than that of inter-site rogue waves, and this difference is particularly pronounced in narrow rogue waves. In particular, the three localized
peaks of a second-order rogue wave generally have different heights owing to their different positions relative to the lattice sites. Numerical simulations by Agafontsev \cite{ref21} showed that weak inter-site coupling can lead to large-amplitude waves localized at only a few lattice sites or even a single site. The temporal evolution of their maximum amplitude can be well approximated by an algebraic law similar to that of the Peregrine soliton solution. Hoffmann et al.~\cite{ref22} further numerically observed
that the discrete Peregrine solution can closely approximate the spatial profiles of large-amplitude waves near their peaks in the AL lattice. These rational solutions with distinct peak configurations provide analytical models for characterizing large-amplitude localized waves \cite{ref23,ref24,ref25}.

Soliton interaction is one of the mechanisms underlying the generation of large-amplitude localized waves, which has been observed in mode-locked fiber lasers and wave tank experiments \cite{ref26,ref27}. Based on the exact \(N\)-soliton solutions of the focusing AL equation, the position and phase shifts induced by soliton interactions have been derived analytically \cite{ref28}. Notably,Rogue-wave-like profiles have been observed in double- and triple-pole solutions of the focusing AL equation \cite{ref30}. Further studies have shown that, adjusting the spatial and temporal shifts of two nonlinear modes can induce amplitude and phase locking, leading to significantly enhanced localized peaks \cite{ref31}. Similarly, the interaction between solitons depends strongly on their relative phase \cite{ref32}. In discrete systems, lattice spacing is an additional factor affecting soliton amplitude, propagation velocity, and collision angle \cite{ref29}. 
Therefore, how to regulate soliton parameters in a discrete lattice to maximize the collision amplitude at a specified space-time point has become a key issue in our study of soliton interactions and amplitude enhancement mechanisms.

Existing studies have investigated the effects of the initial position and relative phase of solitons on their amplitude and propagation velocity after collision by adjusting these two parameters \cite{ref33,ref34}, yet, in discrete lattices, the parameter conditions for achieving the maximum collision amplitude remain insufficiently unexplored. For the focusing NLS equation, to account for the position and phase shifts induced by soliton interactions, Sun \cite{ref35} introduced the concept of asymptotic intermediate states of solitons. By synchronizing the asymptotic intermediate states of each soliton, the soliton synchronization condition is transformed into a system of linear equations regarding position and phase parameters, enabling the collision peak amplitude to reach the sum of the amplitudes of individual solitons. Although the AL equation exhibits similar asymptotic properties of soliton collisions to those of the continuous focusing NLS equation, owing to the discrete dispersion relation and lattice discreteness, additional lattice constraints must be taken into account when constructing the asymptotic middle states and determining the conditions for soliton synchronization \cite{ref36,ref37}. 

 When considering three solitons with different propagation velocities, they can either meet at the same space-time point or collide pairwise at different space-time points \cite{ref38,ref39}. 
 In the AL lattice, the discrete dispersion relation modifies the propagation velocities and phase evolution of solitons, while the collision point may lie between adjacent lattice sites owing to spatial discreteness. Therefore, further investigation is required to determine how lattice discreteness affects soliton synchronization conditions and the resulting collision peaks. For pairwise synchronization at different space-time points, phase compatibility between different collision centers must also be considered. To address these issues, this paper employs the asymptotic middle state based on the exact $N$-soliton solution of the focusing AL equation, to investigate the position and phase conditions for synchronization at the same point and pairwise synchronization at different points, and to examine the influence of lattice spacing on the amplitude and spatiotemporal distribution of collision peaks. Another noteworthy issue is whether discrete rogue wave solutions can locally characterize the large-amplitude waves generated by soliton synchronization, particularly waveforms with multiple collision peaks. Inspired by existing studies \cite{ref40,ref41}, this paper uses a second-order rogue wave solution with a single main peak to fit the waveform near synchronization at the same point. For pairwise synchronization at three distinct points, we consider using a second-order rogue wave solution with a triangular structure to jointly fit the three collision peaks, as well as using three first-order rogue wave solutions for independent fitting, and compare the ability of the two schemes to characterize the local spatiotemporal waveforms of the collision peaks.
 

The structure of this paper is organized as follows. Section 2 derives the position and phase conditions for single-point synchronization based on the three-soliton exact solution of Eq.~(\ref{s01}), and analyzes the influence of lattice spacing on the peak amplitude during collisions. Section 3 establishes the conditions for pairwise synchronization of the three solitons at distinct space-time points, investigating the amplitude characteristics and spatiotemporal distributions of each collision peak. Section 4 employs a second-order rogue wave with a single dominant hump to model the large-amplitude waves arising from single-point synchronization, and compares the fitting efficacy of the second-order rogue wave with three humps arranged in a triangular pattern against three first-order rogue wave solutions for pairwise synchronized waveforms. Finally, we draw conclusions from our study and outline directions of future research.

\section{The asymptotic reductions}

\subsection{Asymptotic expressions for soliton solutions}

\hspace{0.7cm}By employing the bilinear method \cite{ref42}, the solutions to the Eq.~(\ref{s01}) are obtained:
\begin{equation}
 U_n^{(N)}=\mathrm{e}^{\mathrm{i}\pi n/2}\frac{g_N}{f_N},\qquad
 E_j=\mathrm{e}^{\theta_j},\qquad
 \theta_j=k_jn+\omega_jt+\eta_j,
 \label{s02}
\end{equation}
with
\begin{equation}
	\begin{aligned}\label{s03}
		&f_n = \sideset{}{^{\prime}}\sum_{\mu=0,1} \exp \left[ \sum_{j=1}^{2N} \mu_j \theta_j + \sum_{j<m}^{2N} \varphi(j, m) \mu_j \mu_m \right], \\
		&g_n = \sideset{}{^{\prime\prime}}\sum_{\mu=0,1} \exp \left[ \sum_{j=1}^{2N} \mu_j \theta_j + \sum_{j<m}^{2N} \varphi(j, m) \mu_j \mu_m \right], \\
		&g_n^* = \sideset{}{^{\prime\prime\prime}}\sum_{\mu=0,1} \exp \left[ \sum_{j=1}^{2N} \mu_j \theta_j + \sum_{j<m}^{2N} \varphi(j, m) \mu_j \mu_m \right].
	\end{aligned}
\end{equation}
where
$$
 k_j=a_j+\mathrm{i} b_j,\quad a_j>0,\quad \omega_j=\frac{-2\mathrm{i}-2\sinh k_j}{h^2},
 \quad \theta_j = k_j n + \omega_j t.
$$
$$
\sideset{}{^{\prime}}\sum_{\mu=0,1} \mu_j = \sideset{}{^{\prime}}\sum_{\mu=0,1} \mu_{j+N}, \quad \sideset{}{^{\prime\prime}}\sum_{\mu=0,1} \mu_j = 1 + \sideset{}{^{\prime\prime}}\sum_{\mu=0,1} \mu_{j+N}, \quad 1 + \sideset{}{^{\prime\prime\prime}}\sum_{\mu=0,1} \mu_j = \sideset{}{^{\prime\prime\prime}}\sum_{\mu=0,1} \mu_{j+N}.
$$
and
\begin{equation}
	\begin{aligned}\label{s04}
		&\varphi(j, m) = \ln h^2 - \ln \left[ 4 \sinh^2 \left( \frac{k_j + k_m}{2} \right) \right], \quad j = 1, 2, \ldots, N, \ m = N+1, \ldots, 2N,\\
	    &\varphi(j, m) = \ln \left[ 4 \sinh^2 \left( \frac{k_j - k_m}{2} \right) \right] - \ln h^2, \quad j = 1, 2, \ldots, N, \ m = 1, 2, \ldots, N, \quad \text{or} \\
	    &j = N+1, \ldots, 2N, \ m = N+1, \ldots, 2N. 
	\end{aligned}
\end{equation}

For simplify, we can introduce $\Theta_j=\frac{\theta_j+\theta_j^*+\log B_j}{2}$, and single soliton amplitude is $\mathscr{A} =\frac{2\sinh a_j}{h}$.
For $N$-Soliton expression, we have
\begin{equation}
 v_{j}=\frac{2}{h^2 a_j}\sinh a_j \cos b_j,\qquad
 Re \theta_j=a_j n-\frac{2}{h^2} \sinh a_j \cos b_j t,\qquad
 R_{jm}=\frac{\sinh^2 \left(\frac{k_j-k_m}{2}\right)}{\sinh^2 \left(\frac{k_j+k_m^*}{2}\right)}.
\end{equation}
\begin{proposition}
	When the $j$-th soliton collides with the other solitons, its asymptotic expressions before and after the collision are given by
	\begin{equation}
		U_n^{(N)}=\frac{i^n}{2}\,
		\operatorname{sech}\left[
		\Theta_j+\sum_{m=1}^{j-1}\Delta_{jm}
		\right]
		\exp\left[
		\phi_j+\mathrm{i}\sum_{m=1}^{j-1}\Phi_{jm}
		\right], \,\,t \to -\infty,
		\label{s05}
	\end{equation}
	
	\begin{equation}
		U_n^{(N)}=\frac{i^n}{2}\,
		\operatorname{sech}\left[
		\Theta_j+\sum_{m=j+1}^{N}\Delta_{jm}
		\right]
		\exp\left[
		\phi_j+\mathrm{i}\sum_{m=j+1}^{N}\Phi_{jm}
		\right],\,\,t \to +\infty.
		\label{s06}
	\end{equation}
	where
	$$
	\Delta _{jm}=\ln\left| \frac{\sinh^2\left( \frac{k_j-k_m}{2} \right)}{\sinh^2\left( \frac{k_j+k_{m}^{*}}{2} \right)} \right|, \Phi _{jm}=\operatorname{Arg}\left[ \frac{\sinh^2\left( \frac{k_j-k_m}{2} \right)}{\sinh^2\left( \frac{k_j+k_{m}^{*}}{2} \right)} \right] .
	$$
\end{proposition}

\begin{proof}
Given $v_1>v_2>\cdots>v_N$ without loss of generality, taking the limits of the soliton solution as $t \to \infty$ along $\theta_j=\mathrm{const}$, we obtain

$$
	\operatorname{Re}\theta_j=\mathrm{const},\,\,
		n_j=\frac{2}{a_jh^2}\sinh(a_j)\cos(b_j)t+\mathrm{const}
		=v_jt+\mathrm{const}.
$$
Relative to the $j$-th soliton, any other soliton can be written in the form
\begin{equation}
	\begin{aligned}
		\operatorname{Re}\theta_n
		={}&a_n\left(
		\frac{2}{a_jh^2}
		\sinh(a_j)\cos(b_j)t
		-\frac{2}{h^2}
		\sinh(a_n)\cos(b_n)t
		\right)+\mathrm{const}\\
		={}&a_n(v_j-v_n)t+\mathrm{const},
	\end{aligned}
\end{equation}
the above formula is considered separately in the following three cases:
\begin{equation}
	\begin{cases}
		n<j:
		&
		\operatorname{Re}\theta_n\rightarrow+\infty,
		\quad
		\mu_n=\mu_{n+N}=1,
		\\[6pt]
		n>j:
		&
		\operatorname{Re}\theta_n\rightarrow-\infty,
		\quad
		\mu_n=\mu_{n+N}=0,
		\\[6pt]
		n=j:
		&
		\mu_j=\mu_{j+N}=0\,\,\text{or}\,\,1.
	\end{cases}
\end{equation}
When the condidtion $\mu_j=\mu_{j+N}=0$ holds, the value of $f$ is denoted by $F_1$; otherwise, it is denoted by $F_2$, It follows from this definition that the Eq.~(\ref{s03}) $f_n$ takes the form $f_n=F_1+F_2$, among that 
	\begin{equation}
		\begin{aligned}
			F_2=F_1\exp\Bigg[ \theta_j+\theta_j^*+\varphi(j,j+N)+\sum_{\substack{m=1}}^{j-1}\left(\varphi(m,j)+\varphi(j,m+N)+\varphi(m,j+N)+\varphi(m+N,j+N)\right)\Bigg],
		\end{aligned}
	\end{equation}
where
	\begin{equation}
		\begin{aligned}
			\varphi(m,j)
			&=
			\ln\left[
			4\sinh^2\left(\frac{k_m-k_j}{2}\right)
			\right]-\ln h^2,\\ 	\varphi(j,m+N)&=
			\ln h^2-
			\ln\left[
			4\sinh^2\left(\frac{k_j+k_m^*}{2}\right)
			\right], \\
			\varphi(m,j+N)&=\ln h^2-
			\ln\left[
			4\sinh^2\left(\frac{k_m+k_j^*}{2}\right)
			\right],\\ \varphi(m+N,j+N)&=
			\ln\left[
			4\sinh^2\left(\frac{k_m^*-k_j^*}{2}\right)
			\right]-\ln h^2.	
		\end{aligned}
	\end{equation}
	
By direct inspection, one finds
\begin{equation}
	\begin{aligned}
		\varphi(m,j)+\varphi(j,m+N) &=\ln\left[
		\frac{
			\sinh^2\left(\dfrac{k_j-k_m}{2}\right)
		}{
			\sinh^2\left(\dfrac{k_j+k_m^*}{2}\right)
		}
		\right]=\Delta_{jm}+\mathrm{i}\Phi_{jm}, \\
		\varphi(m,j+N)+\varphi(m+N,j+N)
		&= \ln\left[
		\frac{
			\sinh^2\left(\dfrac{k_j^*-k_m^*}{2}\right)
		}{
			\sinh^2\left(\dfrac{k_j^*+k_m}{2}\right)
		}
		\right]=\Delta_{jm}-\mathrm{i}\Phi_{jm}.
	\end{aligned}
\end{equation}

Carrying out the calculation with the above formulas, we obtain
	\begin{equation}
		f_n=F_1\left(
			1+\exp\left[
			2{\Theta}_j
			+2\sum_{m=1}^{j-1}\Delta_{jm}
			\right]
			\right).	
	\end{equation}
	
	As with $f_n$, we apply the same treatment to $g_n$ and again distinguish three cases:
	\begin{equation}
		\begin{cases}
			n<j:
			&
			\operatorname{Re}\theta_n\rightarrow+\infty,
			\quad
			\mu_n=\mu_{n+N}=1,
			\\[6pt]
			n>j:
			&
			\operatorname{Re}\theta_n\rightarrow-\infty,
			\quad
			\mu_n=\mu_{n+N}=0,
			\\[6pt]
			n=j:
			&
			\mu_j=1\,\,\mu_{j+N}=0.
		\end{cases}
	\end{equation}
	
Carrying out the calculation yields
	\begin{equation}
		\begin{aligned}
			g_n
			&=F_1\exp\left[
			\Theta_j+
			\sum_{m=1}^{j-1}
			\left(
			\varphi(j,m+N)+\varphi(m,j)
			\right)
			\right]\\
			&=F_1\exp\left[
			\Theta_j+
			\sum_{m=1}^{j-1}
			\left(
			\Delta_{jm}+\mathrm{i}\Phi_{jm}
			\right)
			\right]\\&=F_1
			\exp\left[
			{\Theta}_j+
			\sum_{m=1}^{j-1}\Delta_{jm}
			\right]
			\exp\left[
			\phi_j+
			\mathrm{i}\sum_{m=1}^{j-1}\Phi_{jm}
			\right],
		\end{aligned}
	\end{equation}
 which in turn allows the entire expression to be cast in the form
\begin{equation}
	\begin{aligned}
		U
		&=\mathrm{i}^n\frac{g_n}{f_n}
		=\mathrm{i}^n
		\frac{
			\exp\left[
			{\Theta}_j+
			\sum_{m=1}^{j-1}\Delta_{jm}
			\right]
			\exp\left[
			\phi_j+
			\mathrm{i}\sum_{m=1}^{j-1}\Phi_{jm}
			\right]
		}{
			1+\exp\left[
			2{\Theta}_j+
			2\sum_{m=1}^{j-1}\Delta_{jm}
			\right]
		}\\
		&=\frac{\mathrm{i}^n}{2}\operatorname{sech}\left[{\Theta}_j+\sum_{m=1}^{j-1}\Delta_{jm}\right]\exp\left[\phi_j+\mathrm{i}\sum_{m=1}^{j-1}\Phi_{jm}\right].
	\end{aligned}
\end{equation}
\end{proof}

Combining the two asymptotic states, we can express the average state of the $j$-th soliton:
\begin{align}
	U=a_j \sech \left(\tilde{\Theta}_j\right) \exp \left(i \tilde{\phi}_j\right),
\end{align}
among position and phase expressed by
$$
\tilde{\Theta}_j=\Theta _j+\frac{1}{2}\left( \sum_{m=1}^{j-1}{\Delta _{jm}}+\sum_{m=j+1}^N{\Delta _{jm}} \right),\,\,\tilde{\phi}_j=\phi _j+\frac{1}{2}\left( \sum_{m=1}^{j-1}{\Phi _{jm}}+\sum_{m=j+1}^N{\Phi _{jm}} \right) .
$$
Using the notion of the asymptotic middle states of solitons, to achieve a synchronous collision of solitons at a prescribed point $(n_p,t_p)$, one must synchronize the evolution of the soliton positions and phases at the given point. It follows that
\begin{equation}
	\begin{aligned}\label{s07}
		\tilde{\varTheta}_j (n_p,t_p)=0,\,\, \tilde{\phi}_j (n_p,t_p)=\phi _c=\phi _b-\frac{1}{2}\ln B_j,
	\end{aligned}
\end{equation}

	\begin{figure}[H]
	   \centering
	   \begin{subfigure}[b]{0.45\textwidth}
		\centering
		\includegraphics[width=\textwidth]{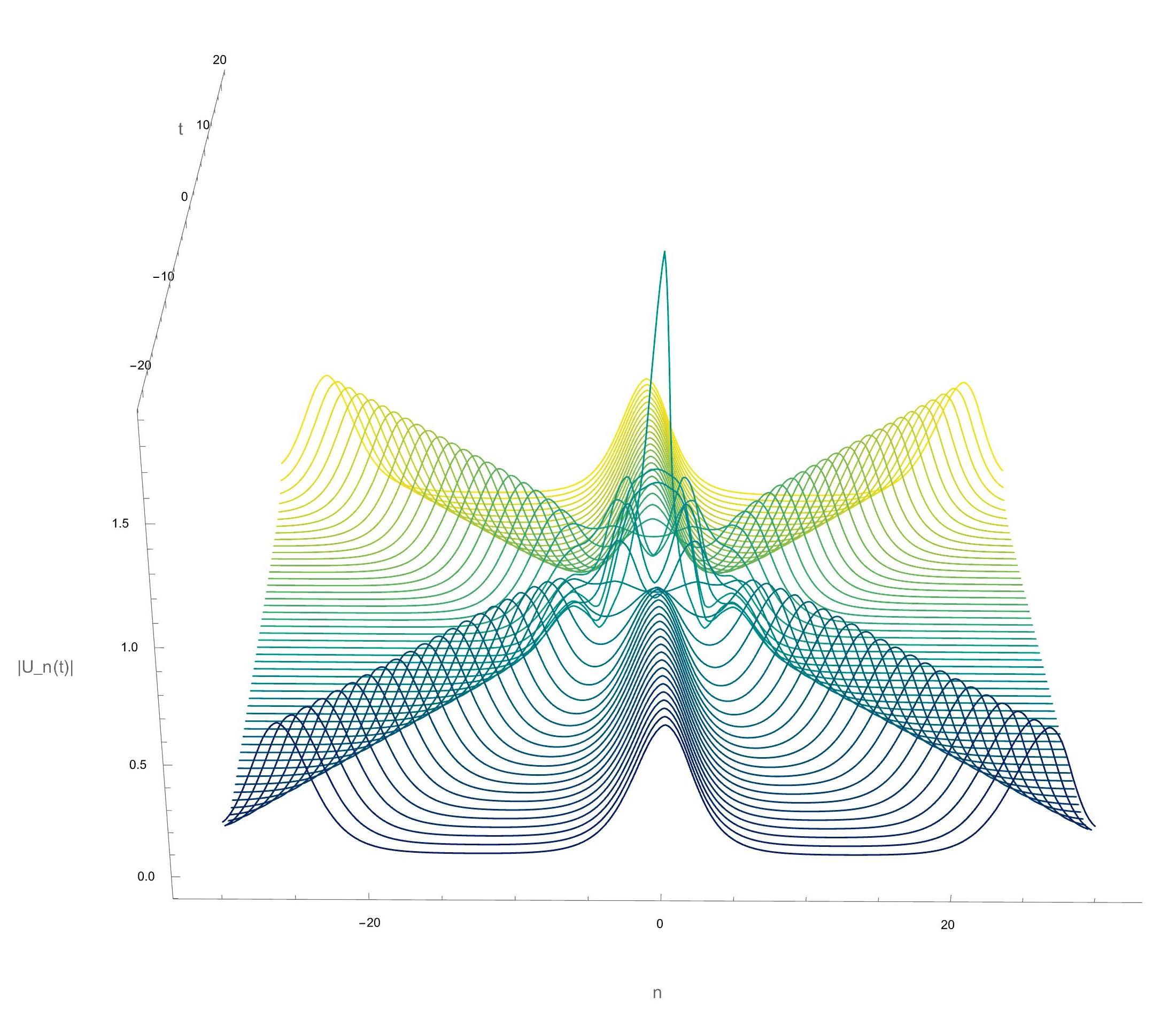}
		\caption{}
	   \end{subfigure}
	   \hfill
	   \begin{subfigure}[b]{0.45\textwidth}
		\centering
		\includegraphics[width=\textwidth]{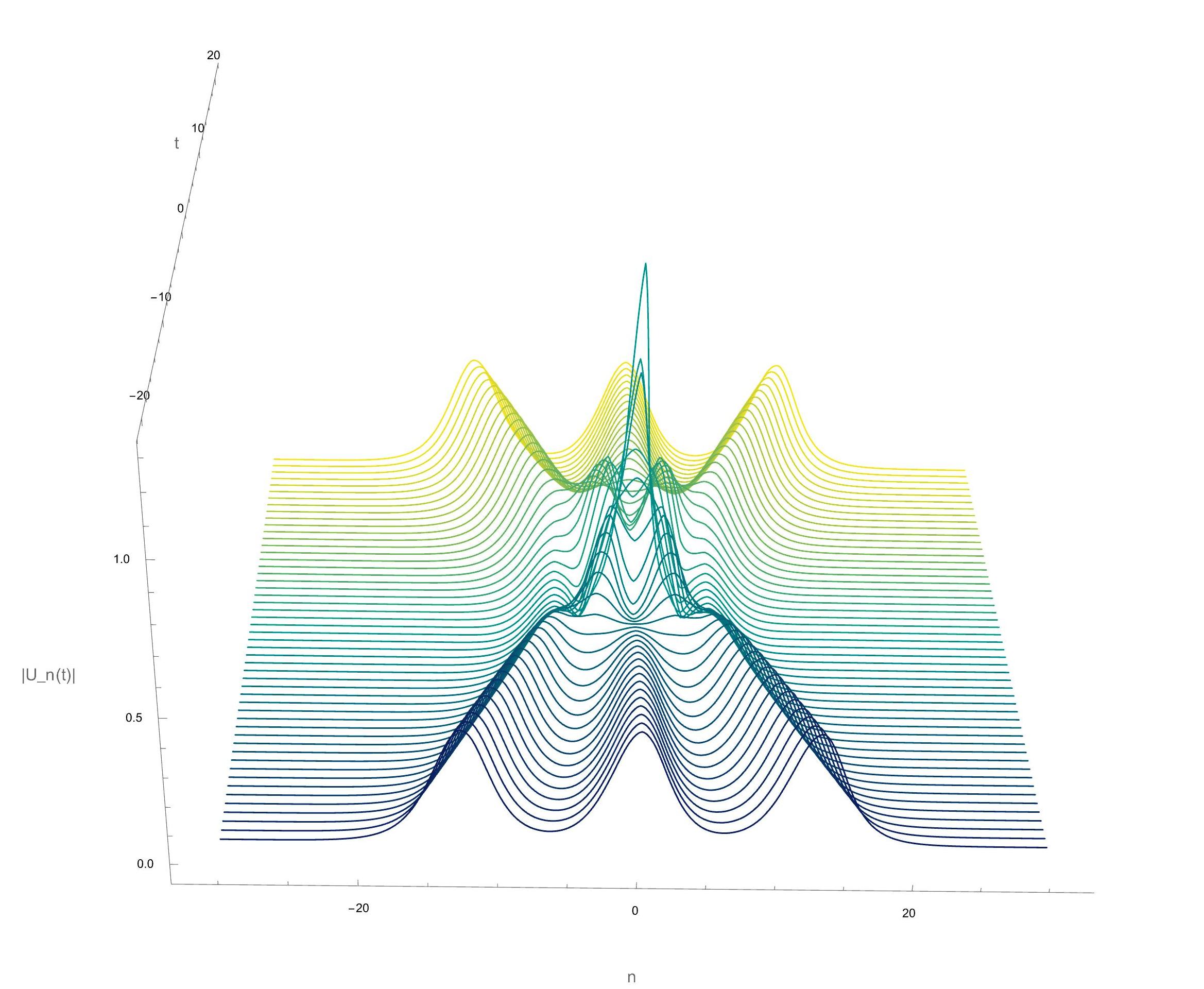}
		\caption{}
	   \end{subfigure}
	\caption{Three-soliton collision at $(0,0)$ for different values of $h$. (a) $h=1$, (b) $h=1.5$.}
	\label{f1}
\end{figure}

\begin{proposition}
	When $N$ solitons undergo a synchronous collision at a common point, the peak amplitude takes the form
	\begin{equation}
	\mathcal A_{\mathrm{center}}=\frac{1}{h}
	\sinh\left[
	\sum_{j=1}^{N}
	\operatorname{arcsinh}(h\mathcal A_j)
	\right].	 \,\, \mathcal A_j = \frac{\sinh \left(a_j\right)}{h}.
	\end{equation}
\end{proposition}

\begin{proof}
	Having prescribed the constants for the synchronized position and phase at $(0,0)$, we can recast the bilinear solution in terms of the asymptotic intermediate state:
\begin{equation}
	\begin{aligned}
	e^{\theta _j} =e^{\varTheta _j+\phi _j} =\frac{2}{h}\,\,e^{\phi _b }\,\,\sinh \left[ \frac{k_j+k_{j}^{*}}{2} \right] \prod_{m\ne j}{\frac{\sinh \left[ \frac{k_j+k_{m}^{*}}{2} \right]}{\sinh \left[ \frac{k_j-k_m}{2} \right]}}.
	\end{aligned}
\end{equation}
In accordance with the form of the above equation, we introduce the following notation:
	\begin{equation}\nonumber
		\begin{aligned}
			A_1 &= \sinh\left(\frac{k_1+k_1^*}{2}\right),
			& A_2 &= \sinh\left(\frac{k_2+k_2^*}{2}\right),
			& A_{12} &= \sinh\left(\frac{k_1+k_2^*}{2}\right),\\
			A_{21} &= \sinh\left(\frac{k_2+k_1^*}{2}\right),
			& D_{12} &= \sinh\left(\frac{k_1-k_2}{2}\right),
			& D_{21} &= \sinh\left(\frac{k_2-k_1}{2}\right),\\
		\end{aligned}
	\end{equation}
where $ D_{12} = -D_{21}, A_{12}^* = A_{21},$ 

\begin{equation}\nonumber
	\begin{aligned}
		e^{\theta_1}
		&= \frac{2}{h}e^{\phi_b}
		A_1\frac{A_{12}}{D_{12}},\,\,
		 e^{\theta_1^*}
		= \frac{2}{h}e^{-\phi_b}
		A_1\frac{A_{12}^*}{D_{12}^*},\,\,
		 e^{\theta_2}
		= \frac{2}{h}e^{\phi_b}
		A_2\frac{A_{21}}{D_{21}},\,\,
		e^{\theta_2^*}
		= \frac{2}{h}e^{-\phi_b}
		A_2\frac{A_{21}^*}{D_{21}^*},\\
		\ell_1&=\frac{h^2}{4}\frac{1}{A_1^2},\,\,
		\ell_2=\frac{h^2}{4}\frac{1}{A_{12}^2},\,\,
		\ell_3=\frac{h^2}{4}\frac{1}{A_{21}^2},\,\,
		\ell_4=\frac{h^2}{4}\frac{1}{A_2^2},\,\,
		\chi=\frac{4}{h^2}D_{12}^2.
	\end{aligned}
\end{equation}
Using the above notation, we reformulate the numerator and denominator of the bilinear solution and carry out the algebraic computation,
\begin{equation}
	\begin{aligned}
		f_n={}&1
		+\ell_1e^{\theta_1+\theta_1^*}
		+\ell_2e^{\theta_1+\theta_2^*}
		+\ell_3e^{\theta_2+\theta_1^*}
		+\ell_4e^{\theta_2+\theta_2^*}
		+\ell e^{\theta_1+\theta_2+\theta_1^*+\theta_2^*}\\
		={}&1+
		\frac{|A_{12}|^2}{|D_{12}|^2}
		-\frac{A_1A_2}{|D_{12}|^2}
		-\frac{A_1A_2}{|D_{12}|^2}
		+\frac{|A_{12}|^2}{|D_{12}|^2}
		+1
		=2\left(
		1+\frac{|A_{12}|^2}{|D_{12}|^2}
		-\frac{A_1A_2}{|D_{12}|^2}
		\right)	\\ ={}&2\left(
		1+\frac{|A_{12}|^2-A_1A_2}{|D_{12}|^2}
		\right)=4.
	\end{aligned}
\end{equation}
For the numerator, a further notation is required,
\begin{equation}\nonumber
	\begin{aligned}	
		L_1=\ell_1\ell_3\chi=\frac{h^2}{4}\frac{D_{12}^2}{A_1^2A_{21}^2},\,\,
		L_2=\ell_2\ell_4\chi=\frac{h^2}{4}\frac{D_{12}^2}{A_{12}^2A_2^2},\,\,
		\ell=\ell_1\ell_2\ell_3\ell_4\chi\chi^*=\frac{h^4}{16}\frac{D_{12}^2(D_{12}^*)^2}
		{A_1^2A_{12}^2A_{21}^2A_2^2},
	\end{aligned}
\end{equation}
with this notation, the numerator is denoted by
\begin{equation}
	\begin{aligned}
		g_n={}&e^{\theta_1}+e^{\theta_2}
		-L_1e^{\theta_1+\theta_2+\theta_1^*}
		+L_2e^{\theta_1+\theta_2+\theta_2^*} 
		=\frac{2}{h}e^{\phi_b}
		\Bigg[\frac{A_1A_{12}-A_2A_{21}}{D_{12}}
		+\frac{A_1A_{21}-A_2A_{12}}{D_{12}^*}\Bigg]\\
		={}&\frac{2}{h}e^{\phi_b}
		\left[
		\frac{\sinh(a_1+a_2)D_{12}}{D_{12}}
		+\frac{\sinh(a_1+a_2)D_{12}^*}{D_{12}^*}
		\right]
		=\frac{2}{h}e^{\phi_b}
		\left[2\sinh(a_1+a_2)\right]\\
		={}&\frac{4}{h}e^{\phi_b}\sinh(a_1+a_2).
	\end{aligned}
\end{equation}
The detailed calculations for the relevant parts of the numerator and denominator are given separately below,
\begin{equation}\nonumber
\begin{aligned}
		A_{12}A_{21}-A_1A_2
		={}&\frac{1}{2}\Bigg[
		\cosh\left(
		\frac{k_1+k_1^*-k_2-k_2^*}{2}
		\right)
		-\cosh\left(
		\frac{k_1+k_2^*-k_2-k_1^*}{2}
		\right)
		\Bigg]\\
		={}&\sinh\left(\frac{k_1-k_2}{2}\right)
		\sinh\left(\frac{k_1^*-k_2^*}{2}\right)
		=D_{12}D_{12}^*,
\end{aligned}
\end{equation}
\begin{equation}\nonumber
	\begin{aligned}
		A_1A_{12}-A_2A_{12}^*
		={}&A_1\left(
		\frac{A_{12}+A_{12}^*}{2}
		+\frac{A_{12}-A_{12}^*}{2}
		\right)
		-A_2\left(
		\frac{A_{12}+A_{12}^*}{2}
		-\frac{A_{12}-A_{12}^*}{2}
		\right)\\
		={}&(A_1-A_2)\frac{A_{12}+A_{12}^*}{2}
		+(A_1+A_2)\frac{A_{12}-A_{12}^*}{2}\\
		={}&\sinh(a_1+a_2)
		\sinh\left(
		\frac{a_1-a_2+\mathrm{i}(b_1-b_2)}{2}
		\right)\\
		={}&\sinh(a_1+a_2)
		\sinh\left(\frac{k_1-k_2}{2}\right)
		=\sinh(a_1+a_2)D_{12}.\\
		A_1A_{12}^*-A_2A_{12}
		={}&(A_1A_{12}-A_2A_{12}^*)^*
		=\sinh(a_1+a_2)D_{12}^*.
	\end{aligned}
\end{equation}

After the above algebraic computations and the simplification of notation, the final bilinear solution is obtained. Its simplified form is given as follows:
\begin{equation}
	\begin{aligned}
		U_n
		=\mathrm{i}^n\frac{g_n}{f_n}
		=\frac{\mathrm{i}^n}{h}e^{\phi_b}\sinh(a_1+a_2).
	\end{aligned}
\end{equation}
From the relation $a_j=\operatorname{arcsinh}(h\mathcal A_j)$, the amplitude at the two-soliton synchronization point can be readily computed, which in turn yields, by generalization, the expression for the amplitude at the $N$-soliton synchronization center, 
$$
		\mathcal A_{\mathrm{center}}=\frac{1}{h}
		\sinh\left[
		\sum_{j=1}^{N}
		\operatorname{arcsinh}(h\mathcal A_j)
		\right].	
$$
\end{proof}

An equivalent expression for the maximum amplitude was also obtained by Adriazola and Kevrekidis \cite{ref43} using Darboux transformations. The present derivation follows directly from the bilinear representation of the synchronized $N$-soliton solution.Furthermore, for three incident solitons of equal amplitude, set
$x=\operatorname{arsinh}(hA)$, we have
\begin{equation}
	\begin{aligned}
		A_{\max}
		=\frac{1}{h}\sinh(3x)
		=\frac{1}{h}\left(3\sinh x+4\sinh^3x\right)
		=\frac{1}{h}\left[3hA+4(hA)^3\right]
		=3A+4h^2A^3.
	\end{aligned}
\end{equation}
so one can analytically derive the ratio of the peak amplitude at the synchronization point to the sum of the incident soliton amplitudes:
$\frac{A_{\max}}{A_1+A_2+A_3}
	=1+\frac43h^2A^2$. As \(h\to 0\), the peak amplitude at the point of synchronous collision can be regarded as approximately equal to the sum of the amplitudes of the three incident solitons, \(3A\), whereas for \(h>0\), the peak amplitude at the point of synchronous collision exceeds the sum of the amplitudes of the three incident solitons, and when the amplitude \(A\) of each incident soliton is held fixed, the amplitude enhancement is directly proportional to the square of the lattice spacing \(h\).

\section{Pairwise synchronization of three solitons at distinct space-time points}

\hspace{0.7cm}We consider three-soliton solutions with different soliton velocities, in which the solitons undergo pairwise collisions at different positions. At $P_{jm}$ the active solitons $j$ and $m$ interact while the spectator $\ell$ is far from the collision region. Each soliton is active in two collisions and acts as the spectator
in the third. Therefore, its initial phase must satisfy a compatibility condition.

\subsection{Determination of the asymptotic middle states}

\hspace{0.7cm}We start from the three-soliton solution Eq.~(\ref{s03}) of the focusing Ablowitz--Ladik lattice. 
For $I\subseteq\{1,2,3,\bar1,\bar2,\bar3\}$, let $d(I)$ count unbarred
indices minus barred indices. With $z_j=E_j$ and $z_{\bar j}=E_j^*$, define
\begin{equation}\label{s302}
	\begin{aligned}
		T(I)&=\prod_{\nu\in I}z_\nu
		\prod_{\substack{\mu,\nu\in I\\\mu<\nu}}E_{\mu\nu},\qquad T(\varnothing)=1,\\
		f_3&=\sum_{d(I)=0}T(I),\qquad g_3=\sum_{d(I)=1}T(I).
	\end{aligned}
\end{equation}
Each unordered pair occurs once. Set
$s_{jr}=\sinh[(k_j-k_r)/2]$ and
$p_{jr}=\sinh[(k_j+k_r^*)/2]$. The interaction factors are
\begin{equation}\label{eq:factors}
	\begin{aligned}
		E_{jr}&=4s_{jr}^2/h^2,\qquad E_{j\bar r}=h^2/(4p_{jr}^2),\\
		E_{\bar j\bar r}&=E_{jr}^*,\qquad
		B_j=E_{j\bar j}=h^2/(4\sinh^2a_j).
	\end{aligned}
\end{equation}
We measure the separation of each soliton from the collision region using its envelope coordinate $\Theta_j$. For an isolated soliton,
\begin{equation}\label{eq:single}
	\begin{aligned}
		|U_1^{(j)}|&=\mathcal A_j\operatorname{sech}\Theta_j,\qquad
		\mathcal A_j=\sinh a_j/h,\\
		\Theta_j&=\ln(\sqrt{B_j}|x_j|)
		=a_j(n-v_jt)+\alpha_j+\tfrac12\ln B_j,\\
		v_j&=-\operatorname{Re}\omega_j/a_j
		=2\sinh a_j\cos b_j/(a_jh^2).
	\end{aligned}
\end{equation}
Here, $v_j$ denotes the velocity of the $j$ th soliton, measured in lattice sites per unit time.
The interaction between the $j$th and $r$th solitons is characterized by the following coefficient.
\begin{equation}\label{s307}
	\begin{aligned}
		R_{jr}&=E_{jr}E_{j\bar r}=(s_{jr}/p_{jr})^2,\\
		\Delta_{jr}&=\ln|R_{jr}|,\qquad \Phi_{jr}=\arg R_{jr}.
	\end{aligned}
\end{equation}

Near a pairwise collision, the two active solitons contribute mixed terms
to both $f_3$ and $g_3$. To retain these terms, we take only the spectator
into its asymptotic regime. For the pair $(1,2)$, group the monomials of
\eqref{s302} according to whether they contain $3$ and $\bar 3$:
\begin{equation}\label{s305}
	\begin{aligned}
		f_3&=F_{00}+x_3F_{10}+x_3^*F_{01}+B_3|x_3|^2F_{11},\\
		g_3&=G_{00}+x_3G_{10}+x_3^*G_{01}+B_3|x_3|^2G_{11}.
	\end{aligned}
\end{equation}
All coefficients are independent of $x_3$ and $x_3^*$.
As $\Theta_3\to-\infty$, only the first terms survive, giving
\begin{equation}\label{eq:three-negative}
	(F_{00},G_{00})=(f_{12},g_{12})(x_1,x_2).
\end{equation}
As $\Theta_3\to+\infty$, division by $B_3|x_3|^2$
selects the last terms. For example,
$T(\{j,3,\bar3\})=B_3|x_3|^2 x_j R_{j3}$.
Removing $3,\bar3$ leaves $d(I)$ unchanged and preserves all factors
within the active pair. Consequently,
\begin{equation}
	(F_{11},G_{11})=(f_{12},g_{12})(x_1R_{13},x_2R_{23}).
\end{equation}

In a neighborhood $\Omega_{jm}$ of an arbitrary collision, assume
that $\Theta_\ell$ has a fixed sign and that
$L_{jm}=\inf_{\Omega_{jm}}|\Theta_\ell|\gg1$.
Write $L=L_{jm}$ and suppress the pair label on the branch index.
The effective variables and normalization are
\begin{equation}\label{eq:branches}
	\begin{aligned}
		\widehat x_r&=x_r R_{r\ell}^{\sigma_\ell},\qquad r=j,m,\\
		(\sigma_\ell,F_{\rm sp})&=
		\begin{cases}
			(0,1),&\Theta_\ell<0,\\
			(1,B_\ell|x_\ell|^2),&\Theta_\ell>0.
		\end{cases}
	\end{aligned}
\end{equation}
Since $\sqrt{B_\ell}|x_\ell|=e^{\Theta_\ell}$, the terms containing
only one of $\ell,\bar\ell$ are $O(e^{-L})$ after normalization.
The remaining discarded group is $O(e^{-2L})$. Thus
\begin{equation}\label{eq:three-localtau}
	\begin{aligned}
		f_3/F_{\rm sp}&=f_{jm}(\widehat x_j,\widehat x_m)+r_f,\\
		g_3/F_{\rm sp}&=g_{jm}(\widehat x_j,\widehat x_m)+r_g,\quad
		r_f,r_g=O(e^{-L}).
	\end{aligned}
\end{equation}
This estimate is uniform for fixed distinct spectral points and bounded
active variables. The collision time may remain finite.

For clarity, set $s=s_{jm}$, $p=p_{jm}$, $S_r=\sinh a_r$, and
\begin{equation}\label{eq:three-paircoeff}
	P=4s^2/h^2,\; B_{jm}=h^2/(4p^2),\;
	q=|R_{jm}|=|s/p|^2 .
\end{equation}
The local tau functions are
\begin{equation}\label{s310}
	\begin{aligned}
		f_{jm}={}&1+B_j|\widehat x_j|^2+B_m|\widehat x_m|^2
		+2\operatorname{Re}(B_{jm}\widehat x_j\widehat x_m^*)\\
		&+q^2B_jB_m|\widehat x_j\widehat x_m|^2,\\
		g_{jm}={}&\widehat x_j+\widehat x_m+PB_jB_{jm}^*|\widehat x_j|^2\widehat x_m\\
		&+PB_{jm}B_m|\widehat x_m|^2\widehat x_j.
	\end{aligned}
\end{equation}
The identity
\begin{equation}\label{s311}
	|p|^2-|s|^2=S_jS_m,\qquad
	|B_{jm}|/\sqrt{B_jB_m}=1-q<1
\end{equation}
implies $0<q<1$ and $f_{jm}\ge1$. The denominator in
\eqref{eq:three-localtau} is therefore bounded away from zero for large $L$.
Taking the ratio gives the additive field estimate
\begin{equation}\label{s314}
	U_3=U_{jm}^{\rm loc}+O(e^{-L}),\qquad
	U_{jm}^{\rm loc}=i^n g_{jm}/f_{jm}.
\end{equation}
It remains valid at a zero of the local field.

The spectator enters the active pair through two shifts:
\begin{equation}\label{eq:three-shifts}
	\begin{aligned}
		\widehat\Theta_r&=\Theta_r+\sigma_\ell\Delta_{r\ell},\\
		\widehat\varphi_r&=\operatorname{Im}\theta_r+\sigma_\ell\Phi_{r\ell}.
	\end{aligned}
\end{equation}
The positive branch displaces the trajectory by
$-\Delta_{r\ell}/a_r$ sites relative to the negative branch.
Which branch is incoming depends on $v_r-v_\ell$.

Within the active pair, taking $\widehat\Theta_m$ to $-\infty$
and $+\infty$ in \eqref{s310} gives the two one-soliton variables
$\widehat x_j$ and $\widehat x_jR_{jm}$, respectively.
To display the envelope and phase shifts separately, follow soliton $j$
in the reduced two-soliton field with $\widehat\Theta_j$ fixed.
As $\widehat\Theta_m\to-\infty$,
\begin{equation}\label{eq:minus-pair}
	U_{jm}^{\rm loc}(n,t)=i^n\mathcal A_j
	\operatorname{sech}\widehat\Theta_j
	\exp(i\widehat\varphi_j)+o(1).
\end{equation}
As $\widehat\Theta_m\to+\infty$,
\begin{equation}\label{eq:plus-pair}
	U_{jm}^{\rm loc}(n,t)=i^n\mathcal A_j
	\operatorname{sech}\!\left(\widehat\Theta_j+\ln q\right)
	\exp\!\left[i\!\left(\widehat\varphi_j+\Phi_{jm}\right)\right]+o(1).
\end{equation}
For $v_j>v_m$, these are the incoming and outgoing states, respectively.
For $v_j<v_m$, their order is reversed. The corresponding center lines satisfy
\begin{equation}\label{eq:three-centerlines}
	\widehat\Theta_j=0,\qquad \widehat\Theta_j+\ln q=0.
\end{equation}
Following the asymptotic middle states construction,
we take the midline between the two asymptotic trajectories of each active soliton.
Their midlines intersect at the collision center $P_{jm}$:
\begin{equation}\label{eq:three-midstate}
	\begin{aligned}
		\xi_r&=\Theta_r+\sigma_\ell\Delta_{r\ell}
		+\tfrac12\ln q,\qquad r=j,m,\\
		\xi_j(P_{jm})&=\xi_m(P_{jm})=0,\quad P_{jm}=(n_{jm},t_{jm}).
	\end{aligned}
\end{equation}
To average the two phases, we use $2\arg(s_{jm}/p_{jm})$ as the
representative of $\Phi_{jm}$, consistent with $R_{jm}=(s_{jm}/p_{jm})^2$.
The asymptotic middle state of soliton $j$ is then
\begin{equation*}
	\widehat U_j^{\mathrm{mid}}(n,t)=i^n\mathcal A_j
	\operatorname{sech}\!\left(\widehat\Theta_j+\frac12\ln q\right)
	\exp\!\left[i\!\left(\widehat\varphi_j+
	\arg\frac{s_{jm}}{p_{jm}}\right)\right].
	\tag{\theequation a}\label{eq:ALpairmid}
\end{equation*}
Interchanging $j$ and $m$ gives the intermediate state of soliton $m$.
The spectator contributes either zero or its full shift.
The mutual shift of the active pair enters with weight $1/2$.
This distinction changes the predicted center even when the spectator
tail is exponentially small.

Write $u_r=\operatorname{Re}\omega_r$ and
$d_r=\alpha_r+\tfrac12\ln B_r+\sigma_\ell\Delta_{r\ell}+\tfrac12\ln q$.
Solving $a_r n_{jm}+u_rt_{jm}+d_r=0$ yields
\begin{equation}\label{eq:three-coordinates}
	\begin{aligned}
		D_{jm}&=a_ju_m-a_mu_j=a_ja_m(v_j-v_m),\\
		n_{jm}&=(u_jd_m-u_md_j)/D_{jm},\\
		t_{jm}&=(a_md_j-a_jd_m)/D_{jm}.
	\end{aligned}
\end{equation}

For each candidate center, the sign and magnitude of $\Theta_\ell$
must agree with the branch and separation assumptions.
We also require distinct centers. If $n_{jm}$ is noninteger,
the values at the neighboring sites must be evaluated separately.
At the intersection, the two intermediate envelopes are centered at the same point.
We next determine how their relative phase affects the collision amplitude.

\subsection{Amplitude analysis of pairwise collisions}

\hspace{0.7cm}At $P_{jm}$ the two moduli satisfy
$\sqrt{B_r}|\widehat x_r|=q^{-1/2}$.
By \eqref{eq:ALpairmid}, the intermediate phases of $j$ and $m$,
after removing the common carrier $i^{n_{jm}}$, are
$\widehat\varphi_j+\arg(s/p)$ and $\widehat\varphi_m+\arg(-s/p^*)$.
Denote the first phase by $\varphi_c$ and the second by $\varphi_c+\chi$.
Since $s_{mj}=-s$ and $p_{mj}=p^*$, the center values satisfy
\begin{equation}\label{s317}
	\begin{aligned}
		\widehat x_j&=\frac{2S_j}{h}e^{i\varphi_c}\frac{p}{s},\quad
		\widehat x_m=-\frac{2S_m}{h}e^{i(\varphi_c+\chi)}\frac{p^*}{s},\\
		\chi&\equiv\widehat\varphi_m-\widehat\varphi_j-\pi
		+2\arg p\pmod{2\pi}.
	\end{aligned}
\end{equation}
Here $\chi=\chi_{jm}$ measures the phase mismatch at $P_{jm}$.
For $\chi=0$, substitution into \eqref{s310} gives $f_{jm,c}=4$ by
\eqref{s311}. Using $S_jp-S_mp^*=\sinh(a_j+a_m)s$ and its conjugate,
we obtain $g_{jm,c}=4e^{i\varphi_c}\sinh(a_j+a_m)/h$. Hence
\begin{equation}\label{s319}
	U_{jm}^{\rm loc}(P_{jm})
	=i^{n_{jm}}e^{i\varphi_c}\frac{\sinh(a_j+a_m)}{h}.
\end{equation}
Using $\mathcal A_r=\sinh a_r/h$, we express the modulus in terms of the
two individual soliton heights:
\begin{equation}\label{s320}
	\mathcal C_h(\mathcal A_j,\mathcal A_m)
	=\frac{\sinh(a_j+a_m)}{h}
	=\mathcal A_j\sqrt{1+h^2\mathcal A_m^2}
	+\mathcal A_m\sqrt{1+h^2\mathcal A_j^2}.
\end{equation}
For three incident solitons of equal amplitude $A_j=A_m=A$, the relations
$$\mathcal C_h^{\mathrm{max}}=2A\sqrt{1+h^2A^2},\qquad \frac{A_{jm}^{\mathrm{loc}}}{2A}
=\sqrt{1+h^2A^2},$$
imply that the local peak amplitude at each synchronization point exceeds the sum of the amplitudes of the two participating solitons for \(h>0\), and that the amplitude enhancement factor increases monotonically with the lattice spacing \(h\) for fixed \(A\).

By Eq.~(\ref{s314}) and the reverse triangle inequality,
\begin{equation}\label{s321}
	|U_3(P_{jm})|=\mathcal C_h(\mathcal A_j,\mathcal A_m)
	+O(e^{-L_{jm}}).
\end{equation}
The leading height is independent of the spectator branch once the
center and phase have been corrected. The small remainder can have
either sign.

To quantify the effect of phase mismatch, keep the two moduli fixed.
Substitution of \eqref{s317} into \eqref{s310} gives
\begin{equation}\label{s322}
	\begin{aligned}
		f_c&=2+2(|p|^2-S_jS_m\cos\chi)/|s|^2,\\
		g_c&=\frac{4e^{i\varphi_c}}{h|s|^2}
		(S_j X-S_m e^{i\chi}Y),
	\end{aligned}
\end{equation}
where $X=\operatorname{Re}(ps^*)$ and $Y=\operatorname{Re}(p^*s^*)$.
With $H_\pm=\sinh(a_j\pm a_m)$,
the addition formulas give
$S_jX-S_mY=H_+|s|^2$ and $S_jX+S_mY=H_-|p|^2$.
Let $\zeta=\sin^2(\chi/2)$ and $W=q+(1-q)\zeta$. Then
\begin{equation}\label{eq:three-general-field}
	\frac{g_c}{f_c}=\frac{e^{i(\varphi_c+\chi/2)}}{hW}
	\left[H_+q\cos(\chi/2)-iH_-\sin(\chi/2)\right].
\end{equation}
The local center amplitude is therefore
\begin{equation}\label{s324}
	\mathcal A_{jm,c}^{\rm loc}(\chi)=
	\frac{\sqrt{H_+^2q^2(1-\zeta)+H_-^2\zeta}}{hW}.
\end{equation}
At $\chi=\pi$ the amplitude is $|H_-|/h$.
For equal heights the local field vanishes, leaving at most an
$O(e^{-L_{jm}})$ contribution from the full field at that center.

The maximum over the relative phase is strict modulo $2\pi$.
Indeed, set $A_\pm=(a_j\pm a_m)/2$ and $y=(b_j-b_m)/2$.
Since $|A_-|<A_+$,
\begin{equation}\label{eq:three-q-real}
	\frac{H_-^2}{H_+^2}\le
	\frac{\sinh^2 A_-}{\sinh^2 A_+}
	\le\frac{\sinh^2 A_-+\sin^2 y}{\sinh^2 A_++\sin^2 y}=q .
\end{equation}
It follows from \eqref{s324} that
\begin{equation}\label{eq:phase-loss}
	\frac{[\mathcal A_{jm,c}^{\rm loc}(\chi)]^2}
	{[\mathcal A_{jm,c}^{\rm loc}(0)]^2}
	\le \frac{q}{q+(1-q)\zeta}<1\qquad(\zeta>0).
\end{equation}
Thus a phase mismatch reduces the amplitude at the geometric center.
The largest value of a mismatched collision may occur elsewhere.

We now impose the three local phase conditions on a single set of
initial phases. With $w_r=\operatorname{Im}\omega_r$, define
\begin{equation}\label{s327}
	\begin{aligned}
		\Gamma_{jm}={}&\pi-2\arg p_{jm}-(b_m-b_j)n_{jm}\\
		&-(w_m-w_j)t_{jm}\\
		&-\sigma_\ell^{(jm)}(\Phi_{m\ell}-\Phi_{j\ell}),\\
		\chi_{jm}\equiv{}&\beta_m-\beta_j-\Gamma_{jm}\pmod{2\pi}.
	\end{aligned}
\end{equation}
Once the positions, spectra, and branches are fixed, there are only
two independent initial phase differences. The three local two-soliton bounds
are attained at their respective centers by a single choice of phases
if and only if
\begin{equation}\label{eq:three-compatibility}
	\Gamma_{12}+\Gamma_{23}-\Gamma_{13}\equiv0\pmod{2\pi}.
\end{equation}
Necessity follows by adding the conditions for $(1,2)$ and $(2,3)$.
For sufficiency, choose $\beta_1$ freely and set
$\beta_2=\beta_1+\Gamma_{12}$, $\beta_3=\beta_1+\Gamma_{13}$.
Equation~\eqref{eq:three-compatibility} then enforces $\chi_{23}=0$.

For these data the three center amplitudes satisfy
\begin{equation}\label{eq:three-events}
	\begin{aligned}
		|U_3(P_{12})|&=\mathcal C_h(\mathcal A_1,\mathcal A_2)+O(e^{-L_{12}}),\\
		|U_3(P_{13})|&=\mathcal C_h(\mathcal A_1,\mathcal A_3)+O(e^{-L_{13}}),\\
		|U_3(P_{23})|&=\mathcal C_h(\mathcal A_2,\mathcal A_3)+O(e^{-L_{23}}).
	\end{aligned}
\end{equation}
Only the conserved individual heights enter these predictions.
For finite separation, Eq.~(\ref{s314}) controls field
values but does not locate the exact extrema.

To quantify the loss when compatibility fails, let $\epsilon$ be the distance of $\Gamma_{12}+\Gamma_{23}-\Gamma_{13}$
from $2\pi\mathbb Z$. The initial phases cancel in
$\chi_{12}+\chi_{23}-\chi_{13}$, so at least one principal mismatch
has magnitude $\ge\epsilon/3$ by the triangle inequality.
For that pair, \eqref{eq:phase-loss} implies
\begin{equation}\label{eq:loss-closure}
	\frac{\mathcal A_{jm,c}^{\rm loc}(\chi_{jm})}
	{\mathcal C_h(\mathcal A_j,\mathcal A_m)}
	\le \left[1+\frac{1-q}{q}\sin^2\!\frac{\epsilon}{6}\right]^{-1/2}.
\end{equation}
No choice of phases removes this loss for $\epsilon>0$.

\begin{figure}[H]
	\centering
	\begin{subfigure}[b]{0.45\textwidth}
		\centering
		\includegraphics[width=\textwidth]{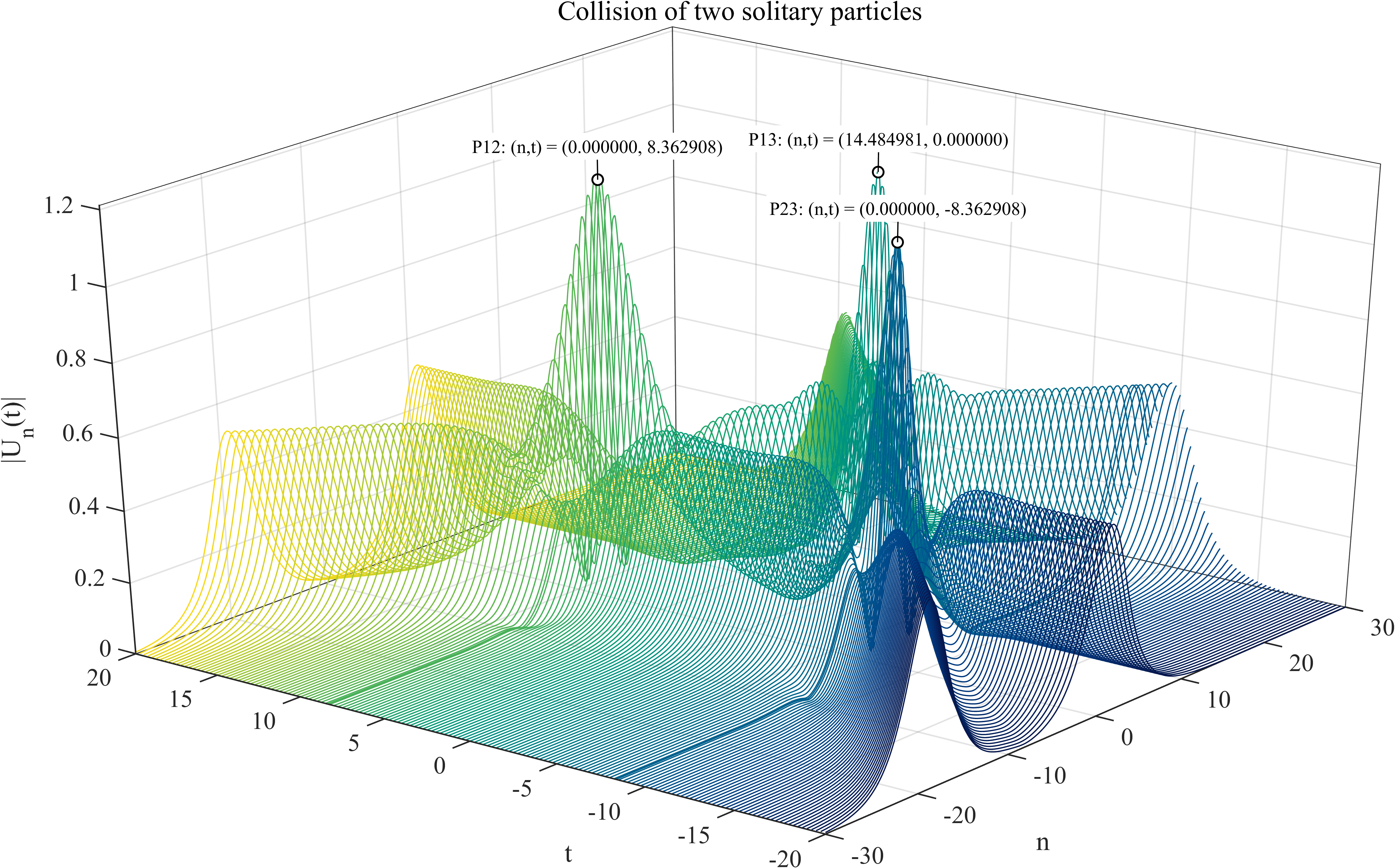}
		\caption{}
	\end{subfigure}
	\hfill
	\begin{subfigure}[b]{0.45\textwidth}
		\centering
		\includegraphics[width=\textwidth]{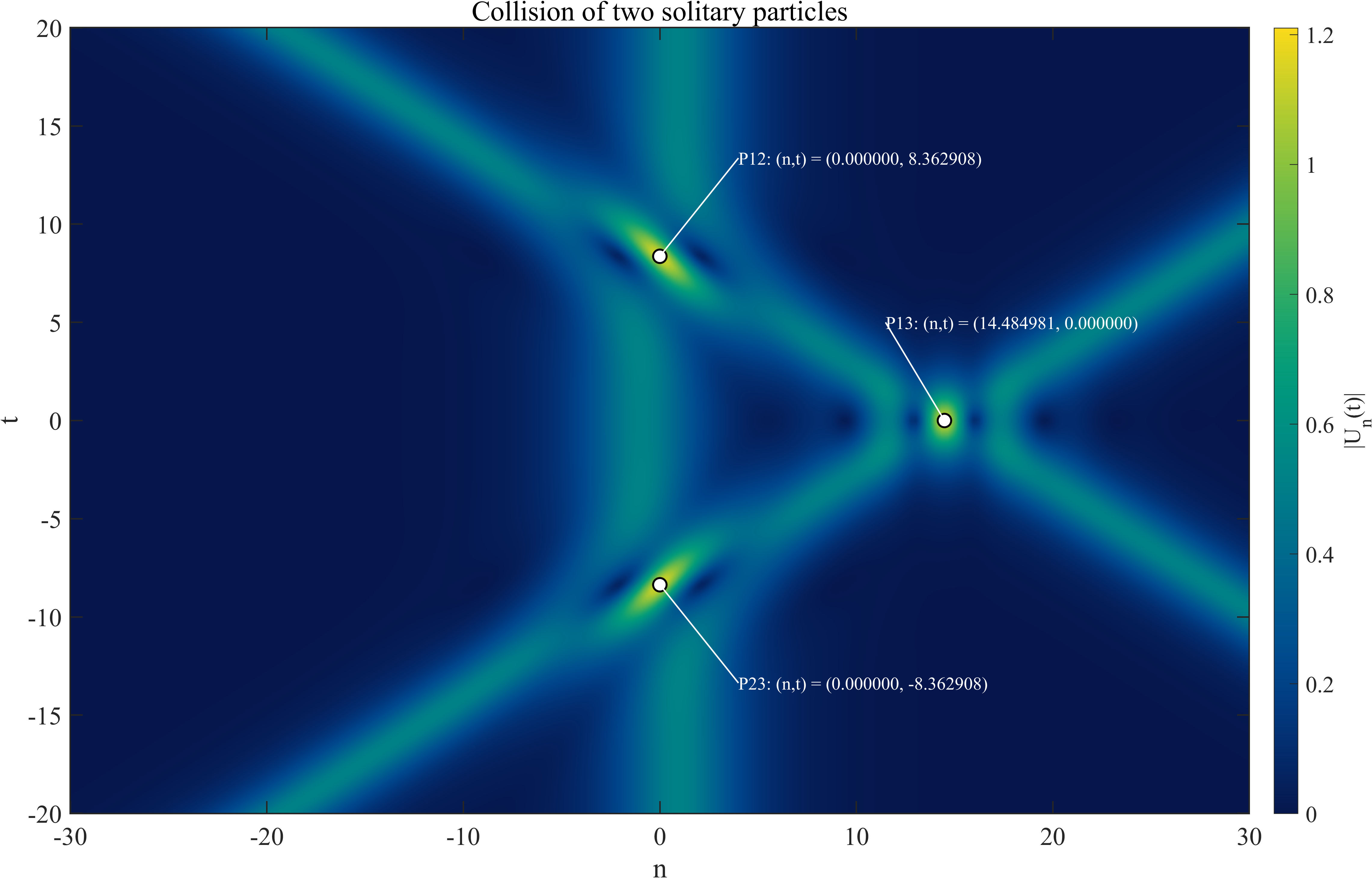}
		\caption{}
	\end{subfigure}
	\hfill
	\begin{subfigure}[b]{0.45\textwidth}
		\centering
		\includegraphics[width=\textwidth]{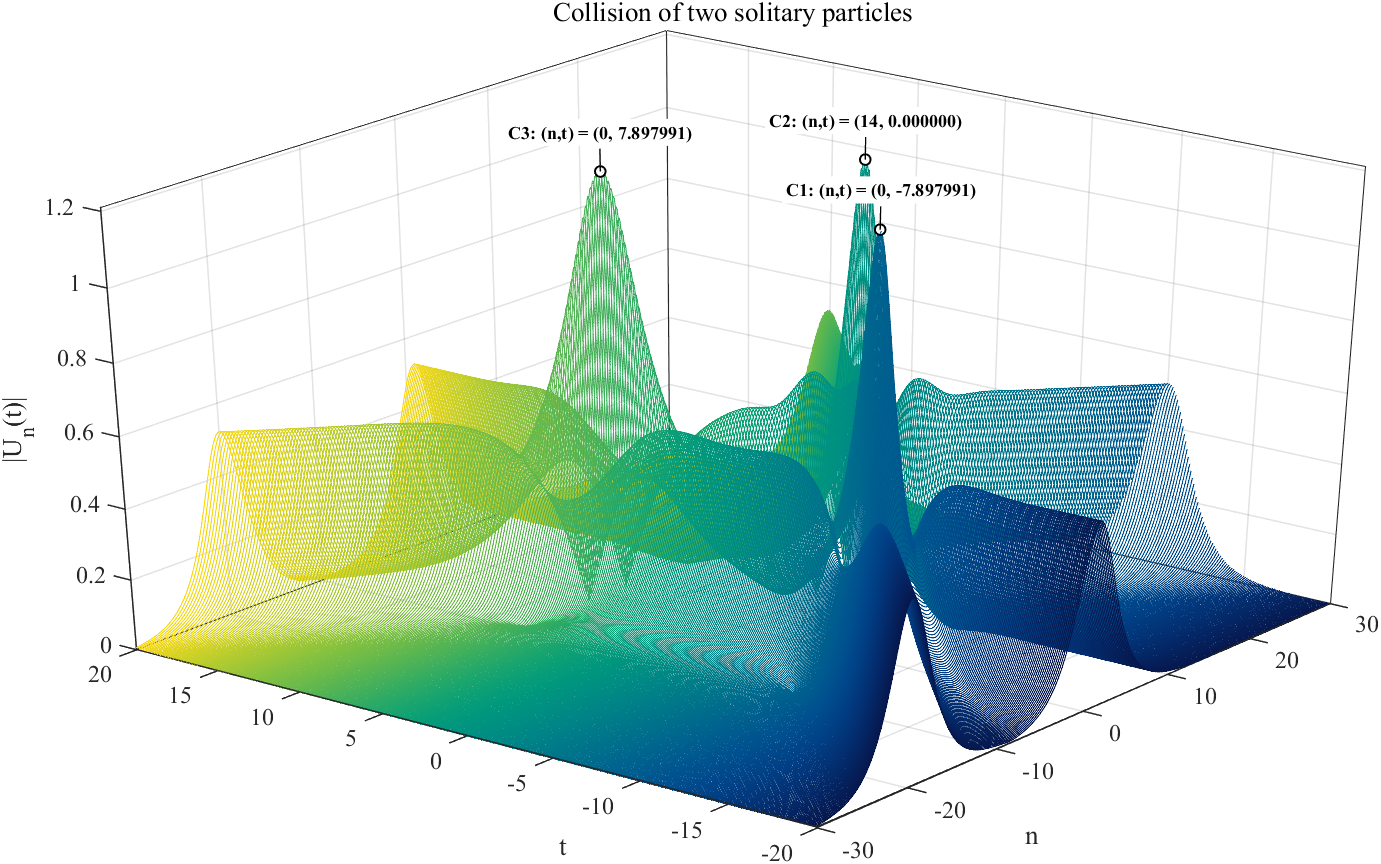}
		\caption{}
	\end{subfigure}
	\hfill
	\begin{subfigure}[b]{0.45\textwidth}
		\centering
		\includegraphics[width=\textwidth]{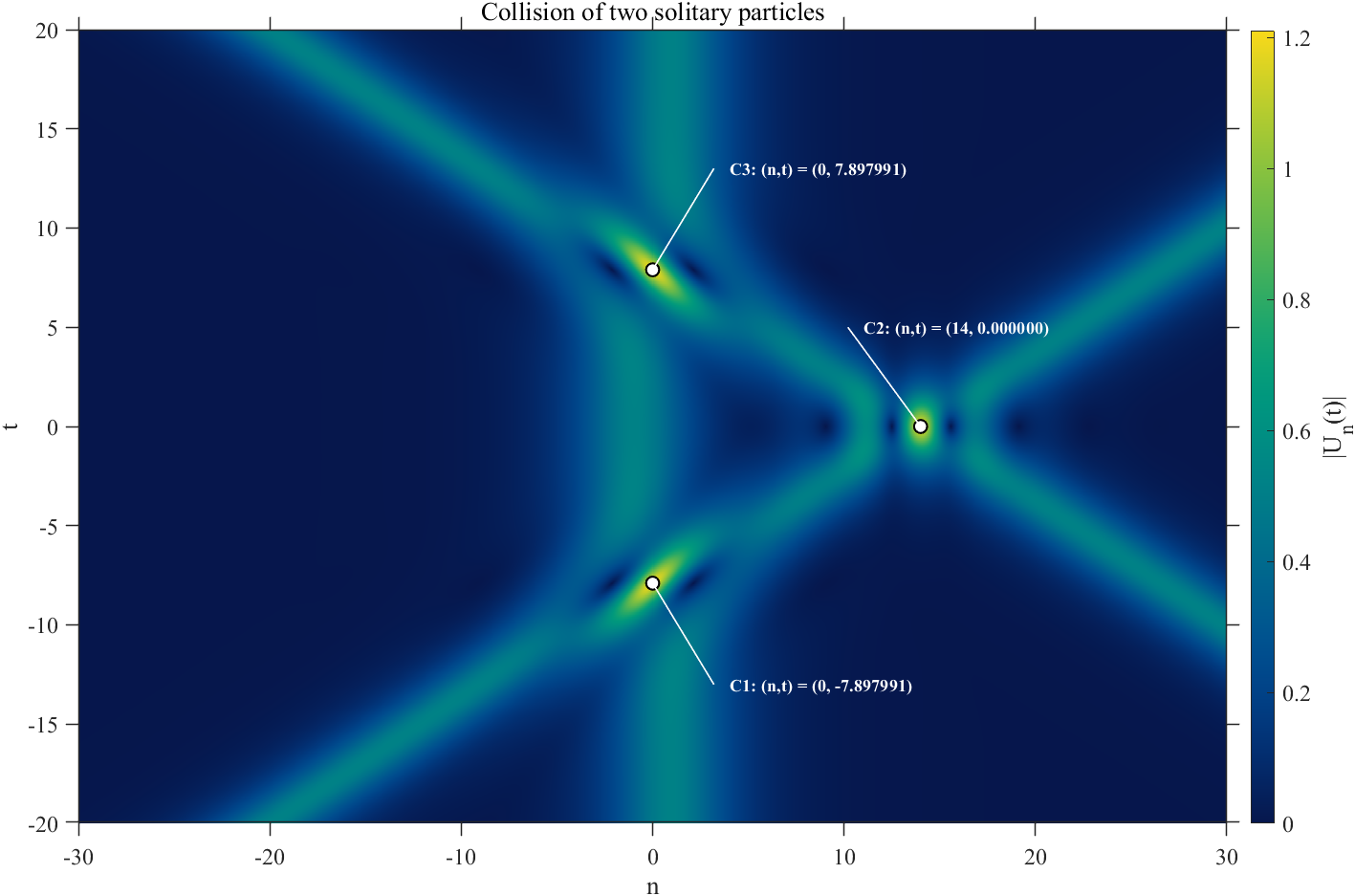}
		\caption{}
	\end{subfigure}
	\hfill
	\begin{subfigure}[b]{0.45\textwidth}
		\centering
		\includegraphics[width=\textwidth]{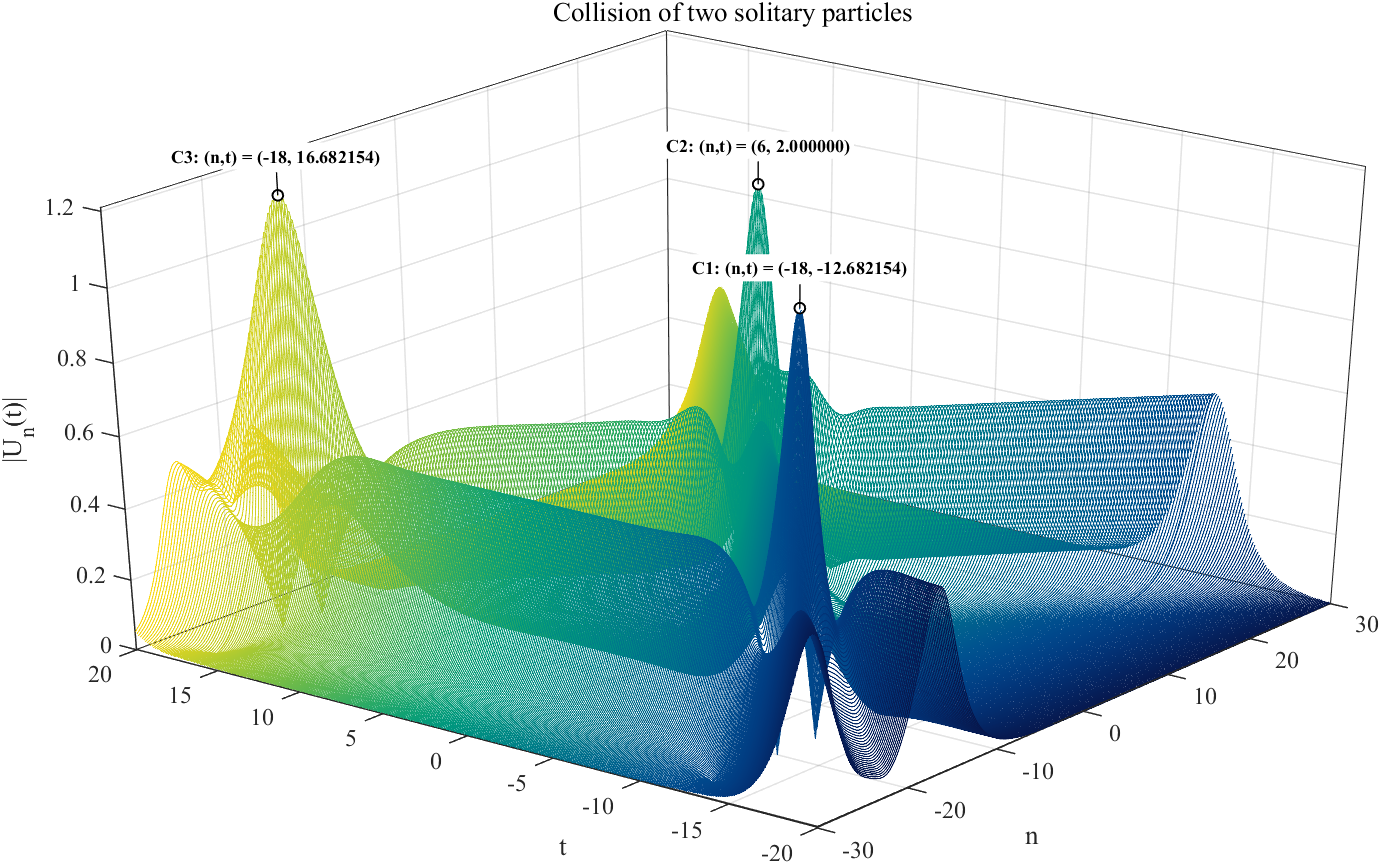}
		\caption{}
	\end{subfigure}
	\hfill
	\begin{subfigure}[b]{0.45\textwidth}
		\centering
		\includegraphics[width=\textwidth]{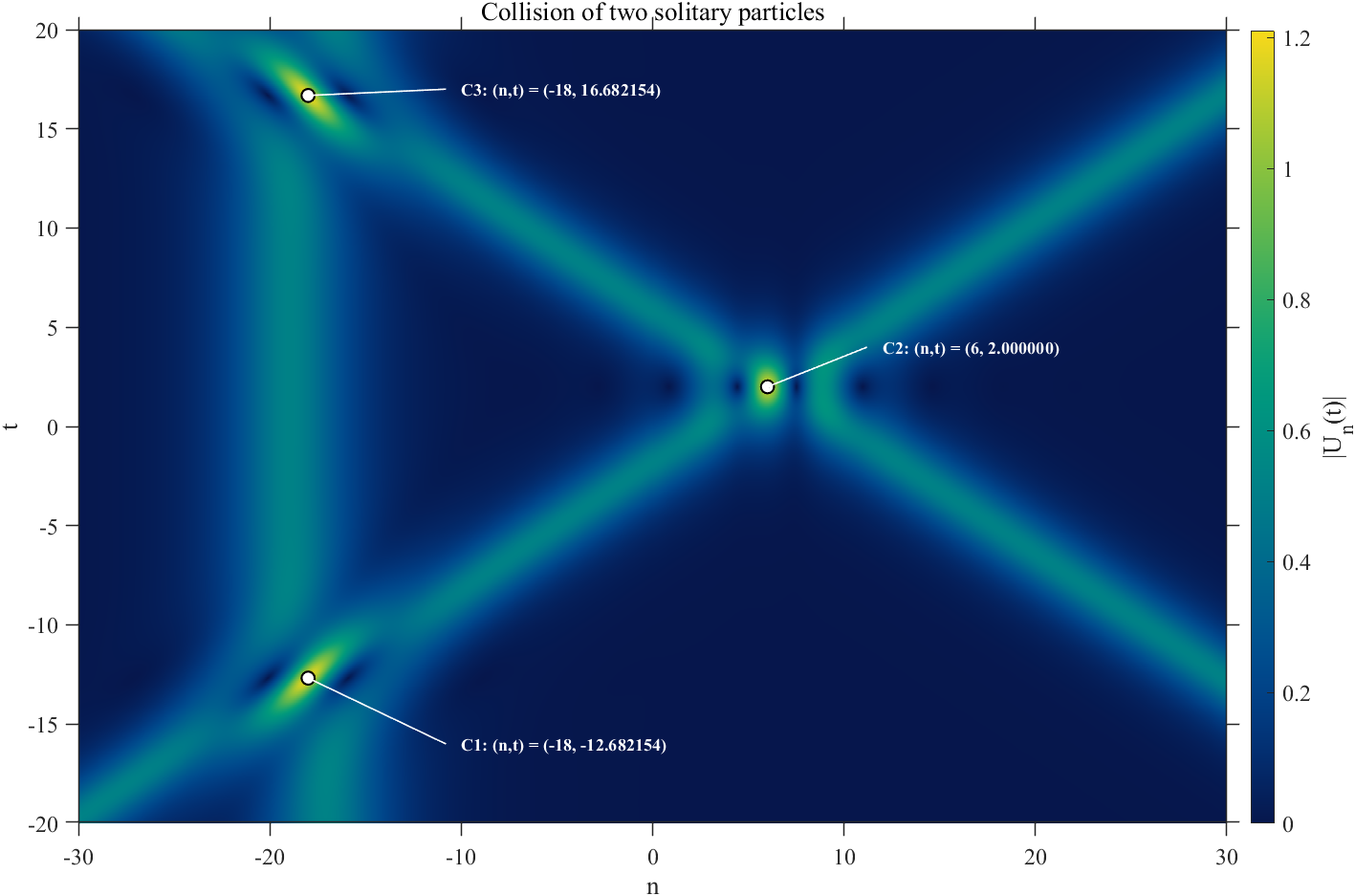}
		\caption{}
	\end{subfigure}
	\caption{Three-soliton pairwise collision schematic. (a) general condition for $p=−6.057493,q=8.060835$, (b) the corresponding integer-lattice case.(c) general condition for $p=−11.024295,q=12.953530$, (d) the corresponding integer-lattice case.(e) general condition for $p=−5.692097,q=7.700857$, (f) the corresponding integer-lattice case.}
	\label{f2}
\end{figure}

Based on the asymptotic middle states and the phase compatibility condition derived above, we plotted the spatiotemporal evolution of the three-soliton solution for different lattice spacings and different positions of the wave peak relative to the lattice sites in Fig.~\ref{f2}, to investigate the effects of these two factors on the peak amplitude attained during the collision. The lattice spacing is set to $h=1$ in all panels of Fig.~\ref{f2}. A comparison of the panels shows that the peak amplitude is higher when the center of the two-soliton collision lies on a lattice site than when it lies between two adjacent lattice sites.

\section{Local waveform comparison}
\hspace{0.7cm}The preceding analysis shows that three-soliton collisions can form large-amplitude waves in both the single-point synchronize and three-point synchronize conditions. As shown in the above figures, the large-amplitude waves generated by soliton synchronization exhibit local spatiotemporal structures near their peaks that resemble those of rational rogue waves. To further quantify this similarity, we numerically fit discrete rational rogue wave solutions to the large-amplitude waves generated by soliton synchronization in the vicinity of their peaks.

We adopt the rogue wave solution of the discrete NLS equation presented in ref.~\cite{ref20}, since the original equations are different, we perform the following transformation on the rogue wave solution:
\begin{equation}
	\tau=-\frac{t}{h^2},\qquad
	R_n^{(N)}(t)=\frac1h e^{-2it/h^2}u_n(\tau).
\end{equation}
The three-soliton field $U_n(t)$ is compared directly with the rogue-wave field $R_n^{(N)}(t)$. In the following calculations, we set the lattice spacing \(h=1\).  With $p=(\rho,\theta,n_0,t_0,\operatorname{Re}a_3,\operatorname{Im}a_3)$, the first- and second-order fields used in the calculation are
\begin{equation}\label{s42}
	\begin{aligned}
		R_n^{(N)}(t;p)=(-1)^N\frac{\rho}{\sqrt{1-\rho^2}}
		\frac{\Sigma^{(N)}_{10}(s,\tau)}{\Sigma^{(N)}_{00}(s,\tau)}
		\exp\!\left[\ii\theta n+\ii\omega(t-t_0)-2\ii t\right],
		\quad N=1,2,
	\end{aligned}
\end{equation}
where $s=n-n_0$, $\tau=-(t-t_0)$, $\omega=2\cos\theta/(1-\rho^2)$ and $0<\rho<1$. The parameter $\rho$ sets the background amplitude, $\theta$ enters the spatial phase, and $a_3$ controls the second-order pattern.
The polynomials $\Sigma_{kl}^{(N)}$ in Eq.~(4.2) are defined by
\begin{equation}
	\begin{aligned}
		\Sigma_{kl}^{(1)}(s,\tau)
		&=x_1y_1+\frac{w}{4},\\
		\Sigma_{kl}^{(2)}(s,\tau)
		&=H_xH_y+\frac{w}{4}(x_1y_1)^2
		+\frac{w^2}{8}x_1y_1+\frac{w^3}{64},
	\end{aligned}
\end{equation}
where
\begin{equation}
	\begin{aligned}
		H_x&=\frac{x_1^3}{3}-\frac{x_1}{12}-x_3-a_3,\\
		H_y&=\frac{y_1^3}{3}-\frac{y_1}{12}-y_3-\overline{a_3},
	\end{aligned}
\end{equation}
with
\begin{equation}
	\begin{aligned}
		x_1={}&(s+k)r_1(\rho)+lr_1(\rho^{-1})
		-\frac{1}{2}+\rho X
		+2(1-\rho^2)r_2(\rho)Y-k,\\
		y_1={}&(s+l)r_1(\rho)+kr_1(\rho^{-1})
		-\frac{1}{2}+\rho Y
		+2(1-\rho^2)r_2(\rho)X-l,\\
		x_3={}&(s+k)r_3(\rho)+lr_3(\rho^{-1})
		+\frac{\rho X}{6}
		+4(1-\rho^2)r_4(\rho)Y,\\
		y_3={}&(s+l)r_3(\rho)+kr_3(\rho^{-1})
		+\frac{\rho Y}{6}
		+4(1-\rho^2)r_4(\rho)X.
	\end{aligned}
\end{equation}
Here,
\begin{equation}
	w=\frac{1-\rho}{1+\rho},\qquad
	X=\frac{\mathrm{i}\tau e^{-\mathrm{i}\theta}}
	{1-\rho^2},\qquad
	Y=-\frac{\mathrm{i}\tau e^{\mathrm{i}\theta}}
	{1-\rho^2},
\end{equation}
and
\begin{equation}
	\begin{aligned}
		r_1(z)&=\frac{z}{1+z},&
		r_2(z)&=\frac{z}{2(1+z)^2},\\
		r_3(z)&=\frac{z(1-z)}{6(1+z)^3},&
		r_4(z)&=\frac{z(1-4z+z^2)}{24(1+z)^4}.
	\end{aligned}
\end{equation}
The auxiliary indices $(k,l)=(1,0)$ and $(0,0)$ correspond
to the numerator and denominator of Eq.~(4.2), respectively.
The overbar denotes complex conjugation. We retain the full complex field, including its background.

\begin{figure}[H]
	\centering
	\begin{subfigure}[b]{0.45\textwidth}
		\centering
		\includegraphics[width=\textwidth]{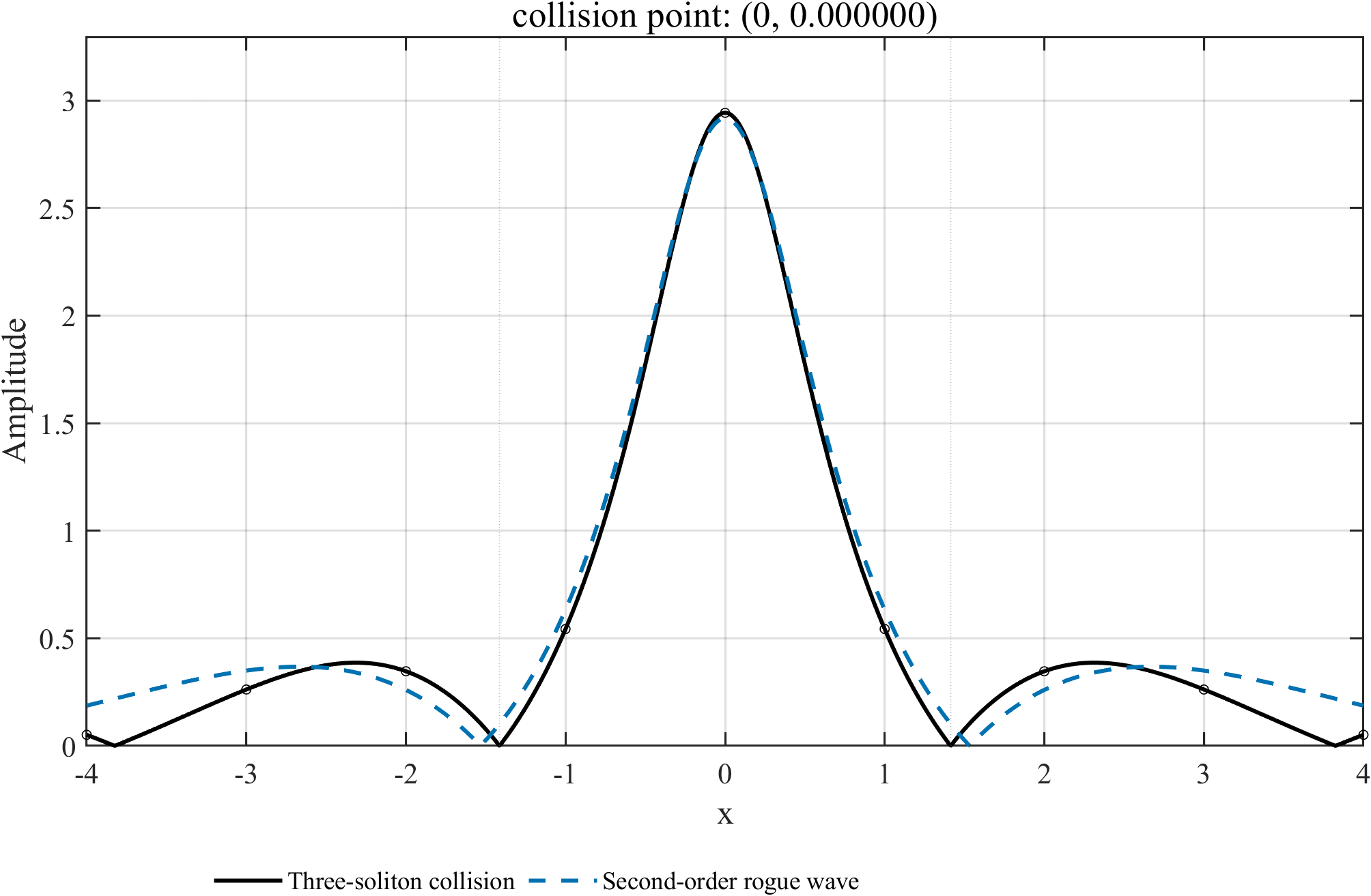}
		\caption{}
	\end{subfigure}
	\hfill
	\begin{subfigure}[b]{0.45\textwidth}
		\centering
		\includegraphics[width=\textwidth]{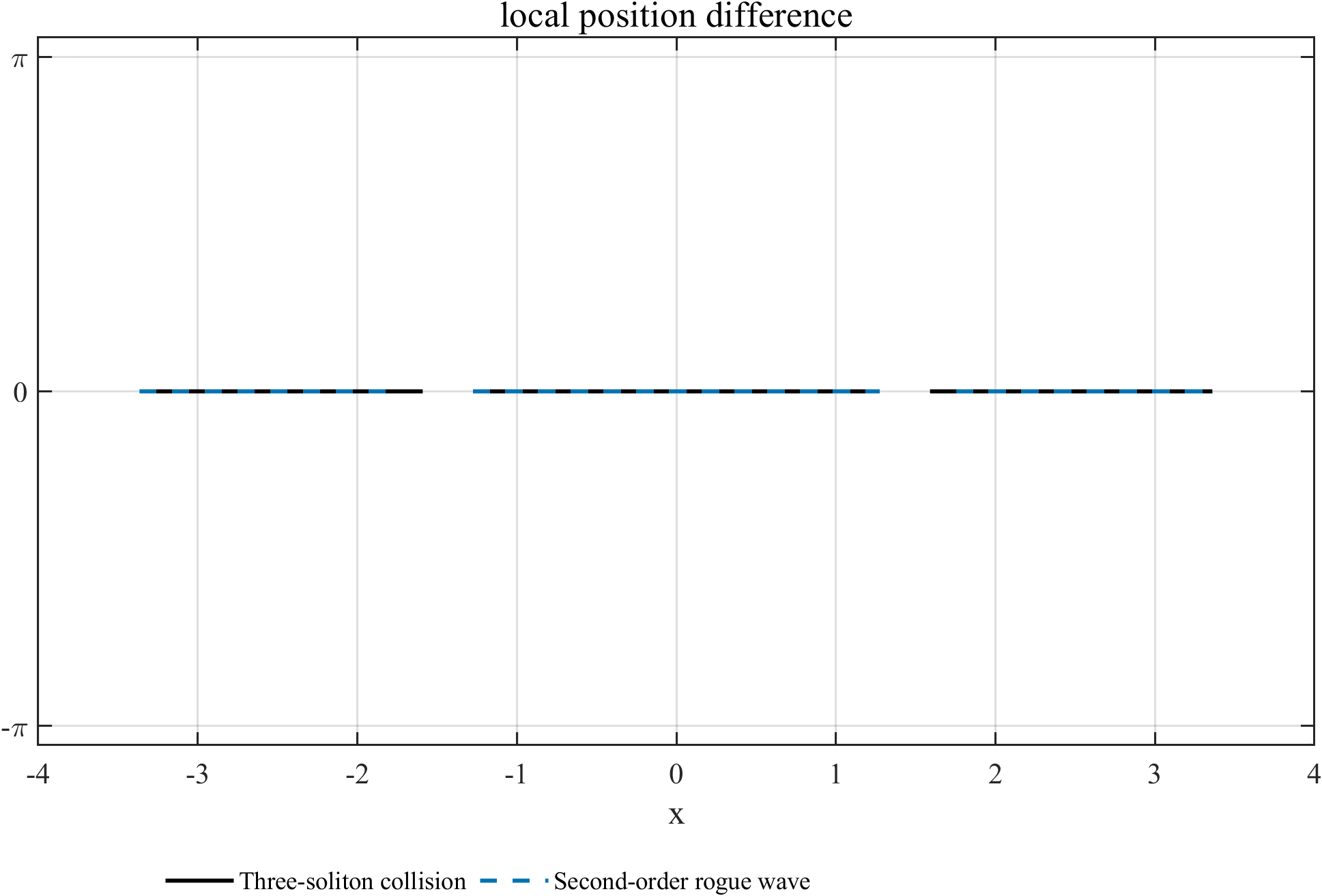}
		\caption{}
	\end{subfigure}
	\caption{Single-point collision. The black curves show the three-soliton field and the blue dashed curves for the second-order rogue wave. The left panels compare spatial and temporal amplitude sections; the right panels show phase differences relative to the three-soliton field.}
	\label{f3}
\end{figure}

\begin{figure}[H]
	\centering
	\begin{subfigure}[b]{0.32\textwidth}
		\centering
		\includegraphics[width=\textwidth]{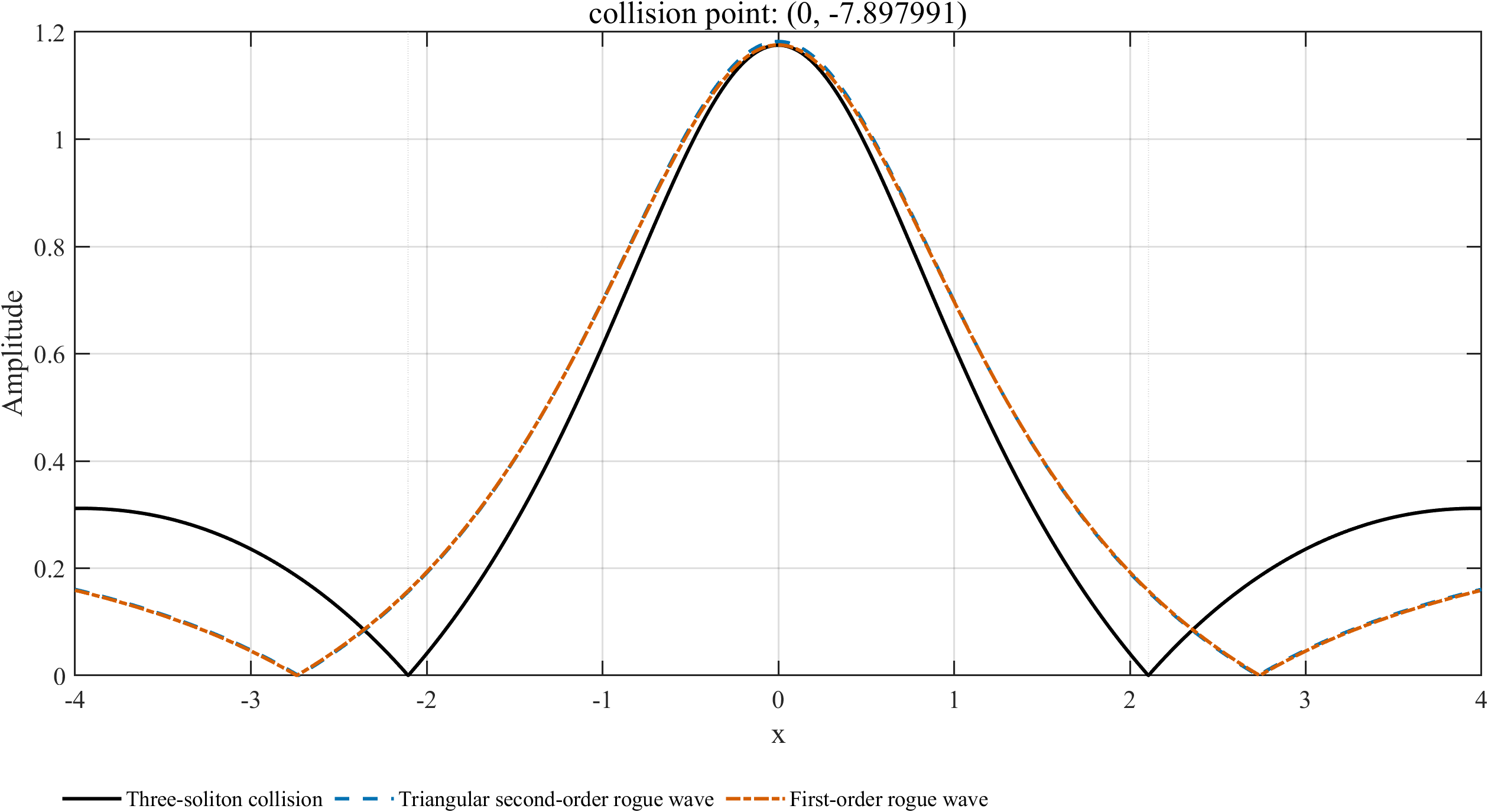}
		\caption{}
	\end{subfigure}
	\hfill
	\begin{subfigure}[b]{0.32\textwidth}
		\centering
		\includegraphics[width=\textwidth]{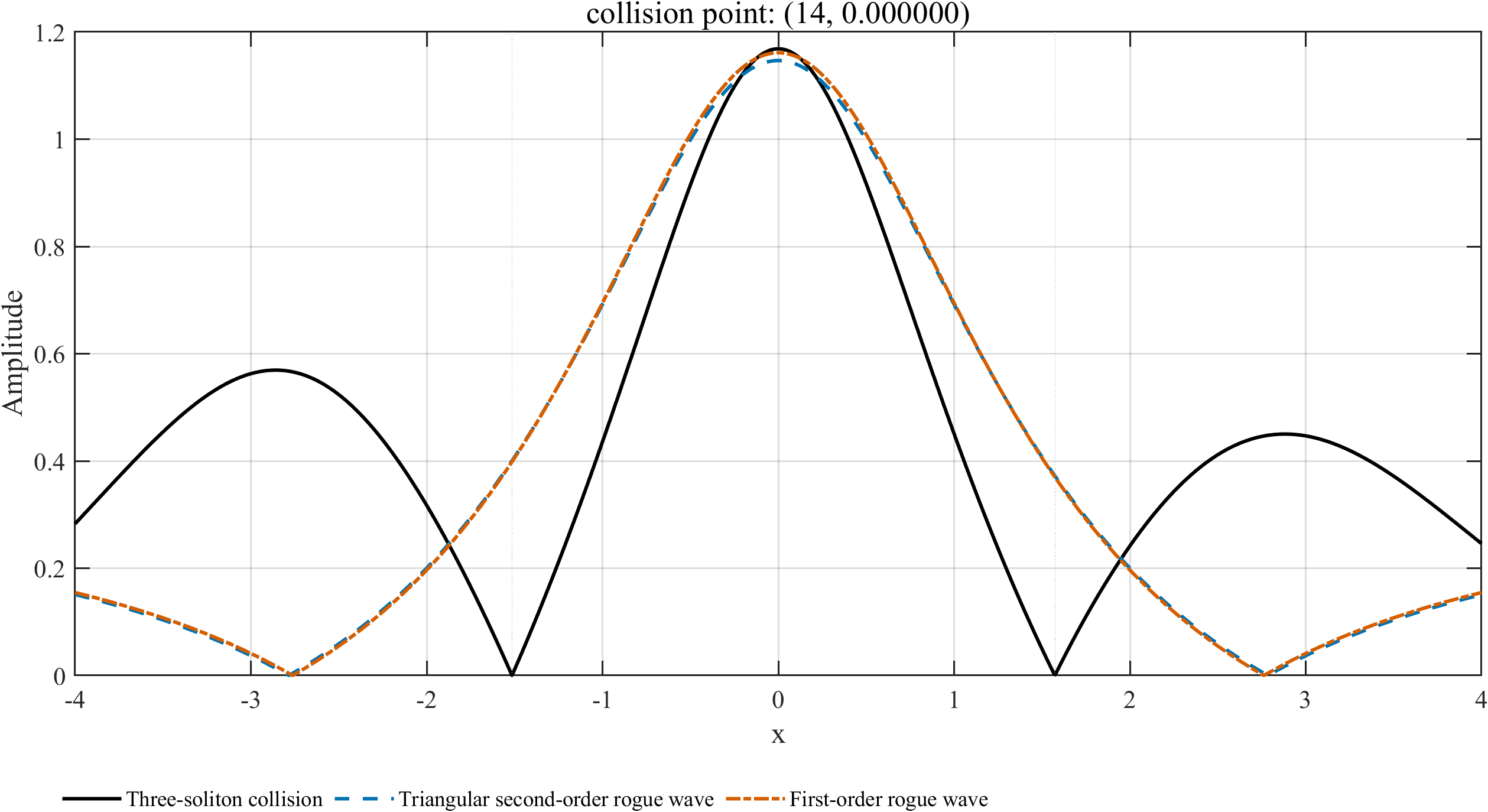}
		\caption{}
	\end{subfigure}
	\hfill
	\begin{subfigure}[b]{0.32\textwidth}
		\centering
		\includegraphics[width=\textwidth]{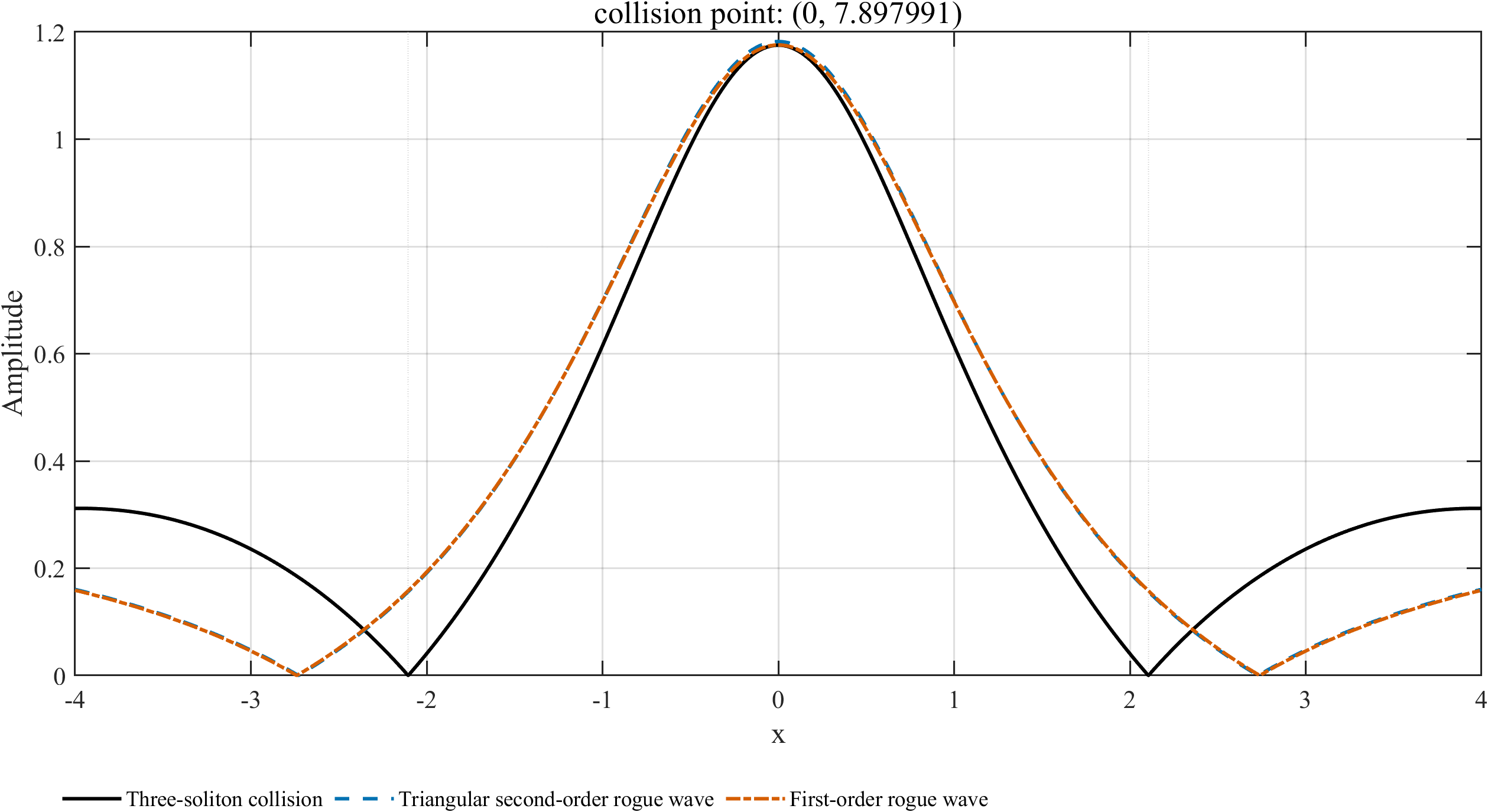}
		\caption{}
	\end{subfigure}
	\hfill
	\begin{subfigure}[b]{0.32\textwidth}
		\centering
		\includegraphics[width=\textwidth]{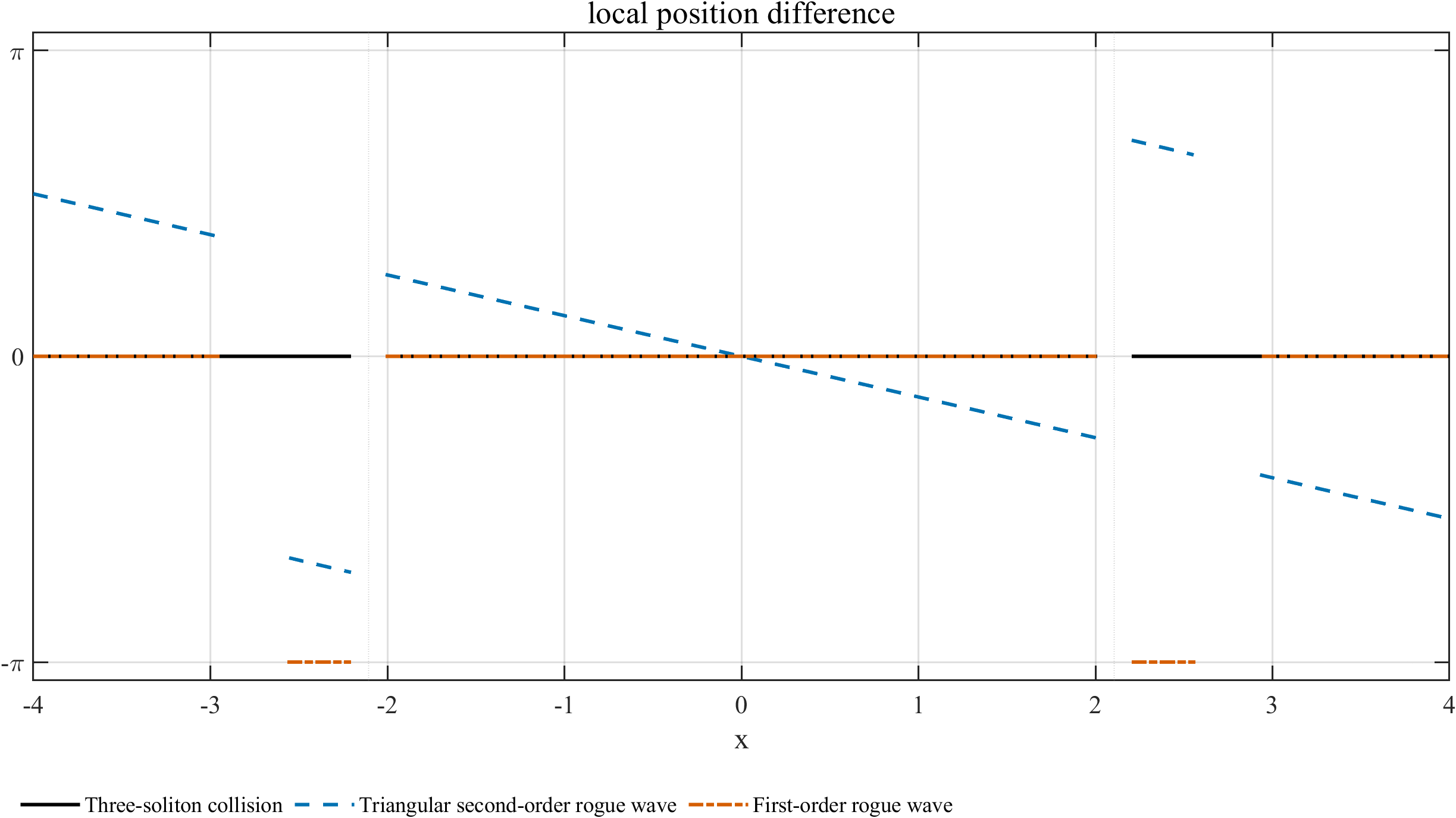}
		\caption{}
	\end{subfigure}
	\hfill
	\begin{subfigure}[b]{0.32\textwidth}
		\centering
		\includegraphics[width=\textwidth]{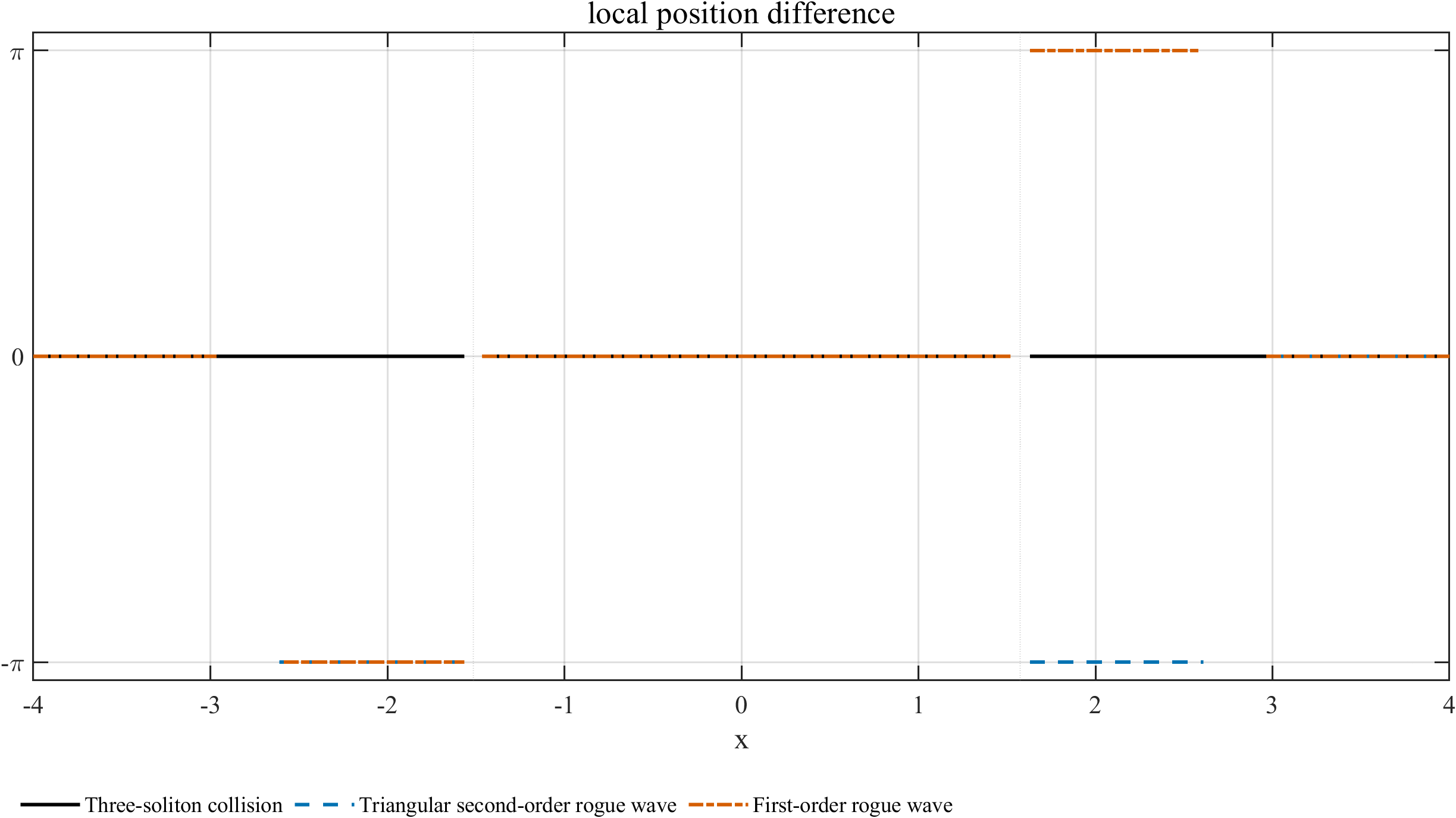}
		\caption{}
	\end{subfigure}
	\hfill
	\begin{subfigure}[b]{0.32\textwidth}
		\centering
		\includegraphics[width=\textwidth]{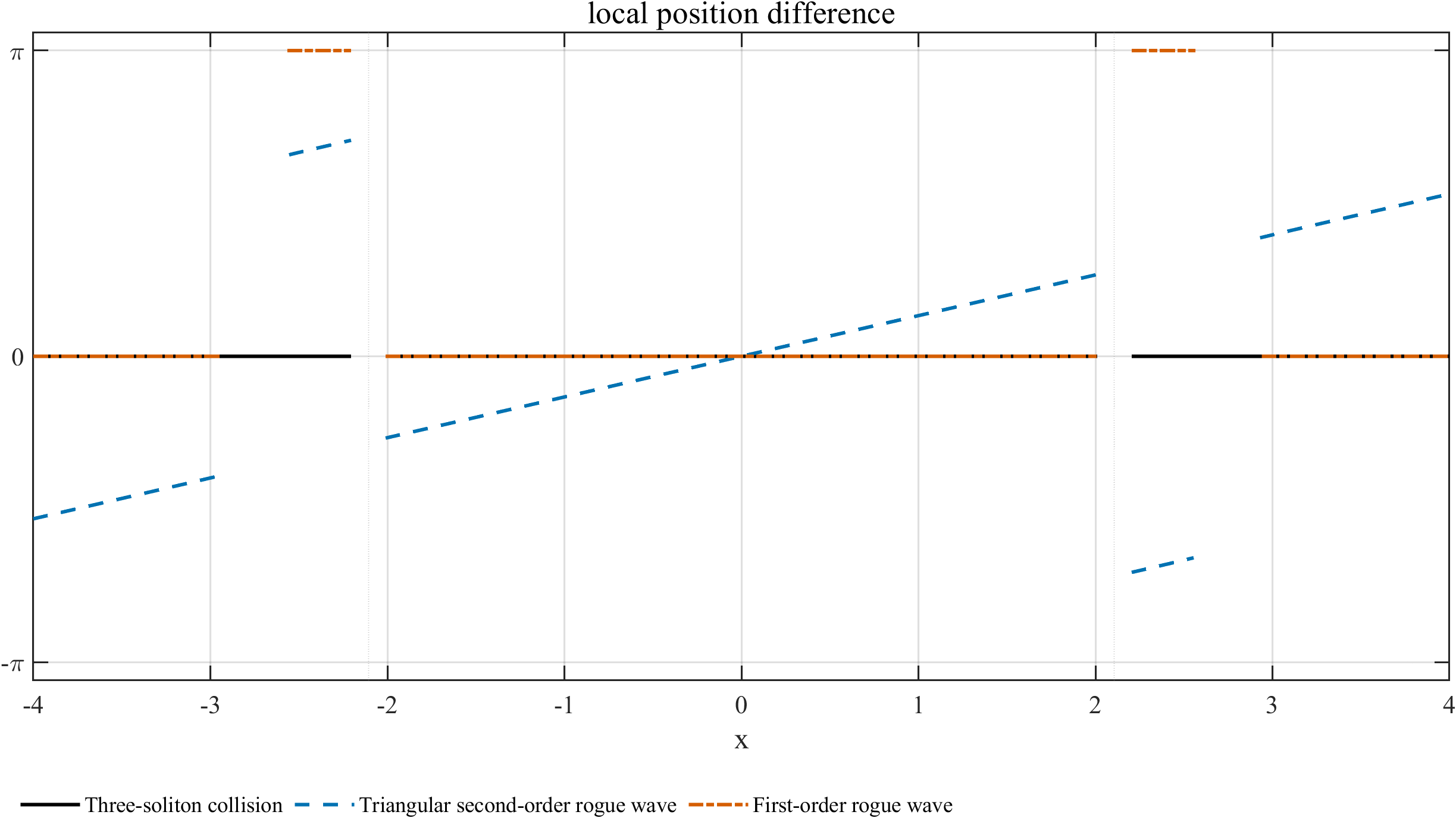}
		\caption{}
	\end{subfigure}
	\caption{Three-soliton pairwise collision schematic. The black curves show the three-soliton field, the blue dashed curves for the second-order Peregrine soliton solution and the orange dashed curves for the first-order  Peregrine soliton solution. The upper panels compare spatial and temporal amplitude sections; the lower panels show phase differences relative to the three-soliton field}
	\label{f4}
\end{figure}

We fit the three-soliton solution with simultaneous synchronization at the same point to the second-order rogue wave solution in Fig.~\ref{f3}. And for Fig.~\ref{f4}, three-soliton solutions with synchronization occurring at distinct points, we perform separate fits to the second-order triangular rogue wave solution and to a configuration of three first-order rogue waves.
to fix the peak position of the first-order rogue wave at the local coordinate origin (0,0) and eliminate the influence of peak position offset on waveform fitting by setting
\begin{equation}
	n_0=-\frac{1+\rho}{2\rho},\qquad t_0=0,\qquad a_3=0.
\end{equation}
A single second-order parameter vector is fitted to all three collisions where its three distinct local maxima are denoted by $(N_j,T_j)$. Their absolute positions and times need not coincide with Eq.~(\ref{s42}). This comparison concerns the shapes, rather than simultaneous values at the target physical times.

For a selected local maximum $(N_j^{(N)},T_j^{(N)})$, define
\begin{equation}
	W_j^{(N)}(x;\ell_j^{(N)})=
	R^{(N)}\!\left(N_j^{(N)}+\frac{x}{\ell_j^{(N)}},T_j^{(N)};p^{(N)}\right),
	\qquad \ell_j^{(N)}>0.
	\label{eq:width}
\end{equation}
For first order, $p^{(1)}$ is event-dependent and $(N_j^{(1)},T_j^{(1)})=(0,0)$. For second order, all three sections use the same $p^{(2)}$.

\begin{equation}
	\widetilde S_j(x)=S_j(x)e^{-\ii\arg S_j(0)},\qquad
	\widetilde W_j^{(N)}(x;\ell)=W_j^{(N)}(x;\ell)e^{-\ii\arg W_j^{(N)}(0;1)}.
	\label{eq:registration}
\end{equation}

For either order and a fixed event, let $A_m=|S_j(x_m)|$, $B_m=|W_j^{(N)}(x_m;\ell)|$, and $D_j=\sum_m w_m A_m^2$. The amplitude and registered complex-field errors are
\begin{align}
	E_{A,j}^{(N)}&=\left[\frac{\sum_m w_m(A_m-B_m)^2}{D_j}\right]^{1/2},\label{eq:EA}\\
	E_{C,j}^{(N)}&=\left[\frac{\sum_m w_m|\widetilde W_j^{(N)}(x_m;\ell)-\widetilde S_j(x_m)|^2}{D_j}\right]^{1/2}.
	\label{eq:EC}
\end{align}
The wrapped local phase difference is
\begin{equation}
	\Delta\varphi_m=\operatorname{Arg}\!\left[\widetilde W_j^{(N)}(x_m;\ell)\overline{\widetilde S_j(x_m)}\right].
\end{equation}
It gives the phase contribution and the weighted phase RMS error
\begin{align}
	(E_{P,j}^{(N)})^2&=\frac{2\sum_m w_m A_mB_m(1-\cos\Delta\varphi_m)}{D_j}
	=(E_{C,j}^{(N)})^2-(E_{A,j}^{(N)})^2,\label{eq:EP}\\
	E_{\varphi,j}^{(N)}&=\left[\frac{\sum_m w_m A_mB_m\Delta\varphi_m^2}{\sum_m w_m A_mB_m}\right]^{1/2}.
	\label{eq:phase}
\end{align}

 Since their far-field boundary conditions differ, the comparison is restricted to the selected collision neighborhoods. 

To test whether the fit persists away from the peak
time, we hold all parameters fixed and compute the relative space--time error
\begin{equation}
	D=\left[\frac{\int_{s_-}^{s_+}\sum_{m\in M}|W(m,s)-S(m,s)|^2\,ds}
	{\int_{s_-}^{s_+}\sum_{m\in M}|S(m,s)|^2\,ds}\right]^{1/2}.
\end{equation}
The set $M$ contains the integer offsets $m$ in the same spatial interval.
The times $s_-<0<s_+$ are the nearest crossings of
$|S(0,s_\pm)|=|S(0,0)|/2$. Both fits use this same target-defined interval.

\begin{table}[htbp]
	\centering
	\caption{Comparison of local fitting errors between first- and
		second-order rogue wave solutions for different soliton
		collision configurations.}
	\label{tab:fitting_errors}
	\small
	\begin{tabular}{@{}lrrrrrr@{}}
		\toprule
		& \multicolumn{2}{c}{$E_A$ (\%)}
		& \multicolumn{2}{c}{$E_\varphi$ (rad)}
		& \multicolumn{2}{c}{$D$ (\%)} \\
		\cmidrule(lr){2-3}
		\cmidrule(lr){4-5}
		\cmidrule(l){6-7}
		Collision & RW1 & RW2 & RW1 & RW2 & RW1 & RW2 \\
		\midrule
		Coincident $(0,0)$
		& 9.05 & 4.34
		& $7.76\times10^{-10}$ & $9.29\times10^{-8}$
		& 29.74 & 13.60 \\
		Outer $(0,\pm7.897991)$
		& 13.45 & 13.45
		& $4.87\times10^{-5}$ & $0.2741$
		& 25.04 & 46.91 \\
		Middle $(14,0)$
		& 29.29 & 29.05
		& $5.11\times10^{-10}$ & $1.21\times10^{-8}$
		& 81.11 & 79.60 \\
		\bottomrule
	\end{tabular}
	
	\vspace{0.5em}
	\begin{minipage}{0.95\linewidth}
		\footnotesize
		\textit{Note.} RW1 and RW2 denote the first- and second-order
		rogue wave solutions, respectively.
		$E_A$ and $E_\varphi$ represent the amplitude and phase
		errors, respectively, and $D$ denotes the relative deviation.
		Coincident refers to the simultaneous collision of three
		solitons at the same space-time point, whereas Outer and
		Middle refer to the two symmetric outer collision peaks
		and the middle collision peak, respectively, arising from
		pairwise synchronization at distinct space-time points.
	\end{minipage}
\end{table}

For single-point synchronous collisions, the three-soliton solution forms a highly localized, large-amplitude wave at the collision center, whose amplitude profile shows good similarity to those of both first- and second-order rogue waves. Both types of rogue waves can reproduce the collision waveform well near the peak. However, as the spatial position gradually moves away from the collision center, the amplitude of the first-order rogue wave decays relatively slowly, whereas the second-order rogue wave matches the three-soliton solution more closely in terms of the width of the main peak and the positions of the two side minima, with the corresponding amplitude error decreasing from 9.05\% to 4.34\%. In addition, the phase of all three remains approximately constant within the main-peak region, and their phase curves are almost completely coincident. Based on the combined comparison of amplitude and phase, the second-order rogue wave can describe the local characteristics of the large-amplitude wave generated by the single-point synchronous collision of three solitons more accurately.

For multi-point synchronous collisions, the amplitude profiles at all three collision centers are similar to those of the first-order rogue wave and the triangular second-order rogue wave. Notably, the amplitude curves of the two types of rogue waves at each collision point are almost coincident, with amplitude errors differing by less than 0.18 percentage points, indicating that the local peaks of the triangular second-order rogue wave have an amplitude structure similar to that of the first-order rogue wave. However, their phase distributions differ. In the first and third collisions, the phase of the three-soliton solution increases and decreases along the spatial direction, respectively, the independently fitted first-order rogue wave can reproduce this variation well, whereas the phase curve of the second-order rogue wave with shared parameters is relatively flat. In the second collision, the phase variation within the main-peak region is small, but because the collision waveform is more spatially localized, the amplitude decay of both types of rogue waves is relatively slow, causing the amplitude error to increase to about 28\%. This shows that the triangular second-order rogue wave can describe, to some extent, the amplitude characteristics of the three local peaks generated by multi-point synchronous collisions, while the independently selected first-order rogue wave is better suited to capturing the local phase variations at different collision points.

\section{Conclusions}
\hspace{0.7cm}This paper takes the focusing AL equation as the model to investigate the amplitude enhancement induced by the synchronous collision of three solitons on the zero background and its local waveform fitting with rational rogue waves on the nonzero background. Based on the exact multisoliton solution, the synchronization condition for $N$ solitons at the same space-time point is established by regulating the position and phase parameters of solitons, and the analytical relationship between the synchronous peak amplitude and the amplitudes of each incident soliton as well as the lattice spacing is obtained. Research shows that the discreteness of the lattice enables the peak amplitude generated by synchronous collisions to exceed the sum of the amplitudes of each incident soliton. Under the condition that the amplitudes of each incident soliton remain unchanged, the larger the lattice spacing, the amplitude enhancement is directly proportional to the square of the lattice spacing \(h\).

On this basis, for the three-soliton case, by imposing the phase compatibility condition, we obtained a three-point synchronization configuration in which the three solitons synchronize pairwise at distinct space-time points. By analyzing the influence of the spectator soliton on the position and phase during the local collision process, the synchronization conditions for each pairwise collision are obtained. Meanwhile, lattice discreteness affects both the amplitude and phase evolution of the solitons. Further algebraic analysis reveals that, for a fixed incident soliton amplitude, the amplitude enhancement at the point of collision increases monotonically with the lattice spacing and exhibits asymptotically linear growth in the large lattice spacing limit. 

Subsequently, to explore the connection between the large-amplitude waves generated by soliton synchronization and discrete rational rogue waves, we use a single-peak second-order rogue wave to locally fit the high peak formed by synchronization at the same space-time point. For the three-peak structure formed by pairwise collisions at distinct space-time points, we employ a triangular second-order rogue wave for joint fitting and three independent first-order rogue waves for peak-by-peak fitting. Numerical comparisons show that the large-amplitude wave generated by synchronization at the same point exhibits an amplitude profile similar to that of the second-order discrete Peregrine soliton solution near the peak. For the three-peak structure formed by collisions at different points, although the triangular second-order rogue wave and the first-order rogue wave show similar results in amplitude waveform fitting, one rogue wave has better expressive ability in phase fitting.

In the future, we will further carry out research on soliton synchronization from two aspects. On the one hand, we will explore the amplitude optimization problem of multiple collision peaks under phase mismatch conditions. On the other hand, we will extend the research on soliton synchronization to non-integrable discrete systems to reveal the respective roles of lattice discreteness and integrable structures in the process of amplitude enhancement and the formation of local rogue wave characteristics.

	\vspace{5mm}\noindent\textbf{Data availability}
\\\hspace*{\parindent}

No data was used for the research described in the article.

\vspace{5mm}\noindent\textbf{Acknowledgements}
\\\hspace*{\parindent}We express our sincere thanks to each
member of our discussion group for their suggestions. This work has been supported by the Fund Program for the Scientific Activities of Selected Returned Overseas Scholars in Shanxi Province under Grant No.20220008, and the Shanxi Province Science Foundation under Grant No.202303021221031.

\FloatBarrier
\bibliographystyle{unsrtnat}
	
\end{document}